\ifdefined\pdfoutput \pdfoutput=1\fi
\ifdefined\pdfminorversion\pdfminorversion=7\fi
\documentclass[aps,prl,twocolumn,10pt,amsmath,amssymb,floatfix]{revtex4-2}

\usepackage{graphicx}
\usepackage{bm}
\usepackage{physics}
\makeatletter
\let\orig@PackageWarning\PackageWarning
\renewcommand{\PackageWarning}[2]{%
  \def\tmp@pkg{#1}\def\tmp@nr{nameref}%
  \ifx\tmp@pkg\tmp@nr\else\orig@PackageWarning{#1}{#2}\fi}
\usepackage[hidelinks,hyperfootnotes=false]{hyperref}
\let\PackageWarning\orig@PackageWarning
\makeatother

\begin{document}

\title{Sub-Picosecond Single-Qubit Raman Control in a Room-Temperature Plasmonic Nanocavity}

\author{Yue You}
\author{Xiao-Jing Du}
\author{Jun He}
\author{Zhong-Jian Yang}
\email[Corresponding author: ]{zjyang@csu.edu.cn}
\affiliation{Hunan Key Laboratory of Nanophotonics and Devices, School of Physics, Central South University, Changsha 410083, China}

\date{\today}

\begin{abstract}
Room-temperature optical control of solid-state emitters is hindered by sub-picosecond phonon dephasing. We show that plasmonic nanocavities provide intense local fields for sub-picosecond gates bypassing this dephasing, while the severe cavity loss is evaded via far-detuned Raman control of a coupled $\Lambda$-type molecule. Under non-Markovian dynamics, smooth pulses at large detuning $\Delta$ preserve virtual-state coherence against incoherent excitation, suppressing cavity loss as $\Delta^{-3}$ per gate. Concurrently, the lossy cavity delivers nearly distortion-free pulses with $>10^3$ off-resonant intensity enhancement below damage thresholds. At $300\text{ K}$, universal single-qubit fidelities reach $\ge 0.995$ ($99.82\%$ per-Clifford fidelity over $50$ gates).
\end{abstract}

\maketitle

All-optical coherent control of room-temperature solid-state quantum emitters---such as quantum dots, organic molecules, and crystal color centers---would combine ultrafast gate speeds with solid-state scalability~\cite{Aharonovich2016,Awschalom2018,Toninelli2021}. At ambient conditions, however, thermal phonon scattering erases optical coherence on sub-picosecond timescales~\cite{Toninelli2021}. Conventional room-temperature implementations therefore manipulate long-lived ground-state spins weakly coupled to lattice vibrations in crystal defects~\cite{Awschalom2018,Arroyo2014} or tailored organometallic molecules~\cite{Bayliss2020} via nanosecond-to-microsecond microwave fields, forfeiting ultrafast optical control while weak zero-phonon-line branching bottlenecks photonic interfaces~\cite{Awschalom2018,Toninelli2021}.

An alternative paradigm operates within the bath correlation time~\cite{Viola1998}, exploiting non-Markovian phonon memory during ultrafast optical driving~\cite{Vagov2007,Ramsay2010}. Although free-space resonant femtosecond control of single molecules has been demonstrated~\cite{Brinks2010,Hildner2011}, off-resonant sub-picosecond driving demands prohibitive far-field intensities that risk wide-area emitter--host photodamage~\cite{Kukura2007,Eggeling1998,Toninelli2021}. Plasmonic nanocavities overcome this barrier via femtosecond field concentration~\cite{Dombi2020,Novotny2011,Baumberg2019,You2025}, enabling room-temperature strong coupling down to the single-emitter limit in subwavelength nanostructures~\cite{Ni2010,Zengin2015,Chikkaraddy2016,Liu2017,Huang2025,Guan2025}. They also integrate readily with hybrid antenna--cavity or metasurface platforms~\cite{Doeleman2016,Tang2024,Do2024} and plasmon-mediated multi-qubit channels~\cite{Tudela2011,Qiu2024}. Yet rapid radiative and Ohmic cavity loss accelerates excited-state decay~\cite{Sauvan2013}, creating a conflict between ultrafast driving and coherent control~\cite{Yang2019}.

In this Letter, we show that far-red-detuned stimulated Raman control resolves this conflict for a room-temperature cavity-coupled $\Lambda$-type molecule. Unlike cryogenic cavity-QED schemes~\cite{Grange2017}, smooth sub-picosecond pulses detuned ($\Delta$) beyond cavity coupling $g$ and vibrational bands combine phonon-memory cancellation with spectral-cutoff decoupling, preserving virtual-state coherence for $\Delta^{-3}$ cavity-loss suppression at fixed rotation angle. Moreover, the broad plasmonic linewidth overcomes the sub-picosecond bandwidth--enhancement trade-off of high-$Q$ dielectric cavities, enabling nearly distortion-free, strongly enhanced driving for thermally robust universal gates and sub-percent-error Clifford sequences.

\begin{figure}[t]
\centering
\includegraphics{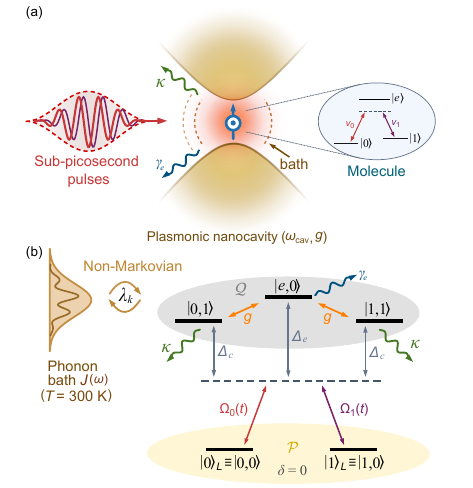}
\caption{Architecture and single-excitation manifold for room-temperature sub-picosecond Raman control. (a) A $\Lambda$-type molecule (non-cavity decay $\gamma_e$) coupled to a plasmonic nanocavity mode ($\omega_{\mathrm{cav}}, g, \kappa$) and a phonon bath, driven by sub-picosecond two-color pulses (inset: bare levels $\{\ket{0},\ket{1},\ket{e}\}$ off-resonantly driven at $\nu_{0,1}$). (b) Rotating-frame five-level manifold (schematic, not to scale) partitioned into protected operational subspace $\mathcal{P}$ ($\delta = 0$) and dissipative excited subspace $\mathcal{Q}$, showing Raman drives $\Omega_{0,1}(t)$ (red arrows) to the dashed rotating-frame zero-energy reference, detunings $\Delta_{e,c}$ measured from this reference, symmetric cavity coupling $g$, decay rates $\gamma_e$ and $\kappa$, and non-Markovian coupling $\lambda_k$ to the $T = 300\text{ K}$ phonon bath $J(\omega)$.}
\label{fig:1}
\end{figure}

We consider a $\Lambda$-type molecule (bare frequencies $\omega_{0,1,e}$) coupled to a plasmonic nanocavity mode (annihilation operator $\hat{a}$, frequency $\omega_{\mathrm{cav}}$, decay rate $\kappa$, coupling $g$) and a phonon bath [Fig.~\ref{fig:1}(a)], with $\ket{0},\ket{1}\leftrightarrow\ket{e}$ driven off-resonantly by two sub-picosecond pulses of carrier frequencies $\nu_{0,1}$ and complex local Rabi amplitudes $\Omega_{0,1}(t)$. Under the rotating-wave approximation in the rotating frame [Supplemental Material (SM), Sec.~I~\cite{SM}], the Hamiltonian reads ($\hbar = 1$)
\begin{multline}
\hat{H}(t) = \left[\Delta_e + \sum_k \lambda_k (\hat{b}_k^\dagger + \hat{b}_k)\right]\hat{\sigma}_{ee} + \delta\hat{\sigma}_{11} + \Delta_c\hat{a}^\dagger\hat{a} \\
+ \sum_{j=0,1}\left[\left(g\hat{a} + \frac{\Omega_j(t)}{2}\right)\hat{\sigma}_{ej} + \mathrm{H.c.}\right] + \sum_k \omega_k \hat{b}_k^\dagger\hat{b}_k,
\label{eq:H_rwa}
\end{multline}
where $\hat{\sigma}_{xx'} \equiv \ket{x}\bra{x'}$ ($x,x'\in\{0,1,e\}$), $\hat{b}_k$ annihilates a phonon of frequency $\omega_k$ and coupling $\lambda_k$, $\Delta_e = \omega_e - \omega_0 - \nu_0$ and $\Delta_c = \omega_{\mathrm{cav}} - \nu_1$ are the excited-state and cavity detunings, and $\delta = (\omega_1 - \omega_0) - (\nu_0 - \nu_1)$ is the two-photon Raman detuning.

Equation~\eqref{eq:H_rwa} assumes near-degenerate ground sublevels on a common electronic potential surface ($|\omega_1 - \omega_0| \ll t_{\mathrm{gate}}^{-1}$ for gate time $t_{\mathrm{gate}}$), which restricts phonon coupling to $\ket{e}$ and keeps the cavity interaction time-independent. It further assumes orthogonal dipole selection rules with symmetric nanogap coupling for independent two-channel driving~\cite{Press2008,You2025}, and a spacer-positioned emitter~\cite{Chikkaraddy2018,Ojambati2019} where the dipolar mode dominates over short-range quenching~\cite{Anger2006,Delga2014,Franke2019}. For negligible multi-excitation occupancy, truncating to the single-excitation basis $\ket{x,n}$ (photon number $n\in\{0,1\}$) partitions the space into the protected operational subspace $\mathcal{P} = \mathrm{span}\{\ket{0}_L \equiv \ket{0,0},\,\ket{1}_L \equiv \ket{1,0}\}$ and the dissipative excited subspace $\mathcal{Q} = \mathrm{span}\{\ket{e,0},\ket{0,1},\ket{1,1}\}$ [Fig.~\ref{fig:1}(b)].

To avoid over-dressing slow lattice modes alongside fast intramolecular vibrations, we apply an excited-state variational polaron transformation (VPT)~\cite{McCutcheon2011,Nazir2016} with displacement fraction $F(\omega)\in[0,1]$ (SM, Sec.~II~\cite{SM}), leaving $\mathcal{P}$ untouched while keeping $F(\omega)\ll 1$ for slow modes and partially dressing high-frequency vibrations. Absorbing the thermal displacement expectation $B$ ($1 - B \ll 1$ across cryogenic to above-ambient temperatures; Fig.~S1~\cite{SM}) yields the renormalized system Hamiltonian $\hat{H}_S(t)$ with polaron-shifted detuning $\tilde{\Delta}_e = \Delta_e + R$ ($R < 0$) and couplings $\tilde{g} = Bg$, $\tilde{\Omega}_j(t) = B\Omega_j(t)$.

We then trace out the phonon bath from a factorized initial state $\hat{\rho}(0) = \hat{\rho}_S(0)\otimes\hat{\rho}_{\mathrm{ph}}$ to obtain the second-order time-convolutionless master equation (SM, Sec.~III~\cite{SM})
\begin{multline}
\frac{d\hat{\rho}_S(t)}{dt} = -i[\hat{H}_S(t),\hat{\rho}_S(t)] + \kappa \mathcal{D}[\hat{a}]\hat{\rho}_S(t) \\
+ \sum_{j=0,1}\gamma_j \mathcal{D}[\hat{\sigma}_{je}]\hat{\rho}_S(t) + \mathcal{K}_{\mathrm{ph}}[\hat{\rho}_S(t)],
\label{eq:tcl2_me}
\end{multline}
where $\mathcal{D}[\hat{\mathcal{O}}]\hat{\rho}_S = \hat{\mathcal{O}}\hat{\rho}_S\hat{\mathcal{O}}^\dagger - \frac{1}{2}\{\hat{\mathcal{O}}^\dagger\hat{\mathcal{O}},\hat{\rho}_S\}$, $\gamma_j$ is the non-cavity $\ket{e}\to\ket{j}$ decay rate (total $\gamma_e = \gamma_0 + \gamma_1$), and $\mathcal{K}_{\mathrm{ph}}$ is the phonon dissipator.

Through $\tilde{g}$ and $\kappa$, the nanocavity opens the decay pathway $\ket{e,0} \leftrightarrow \ket{j,1} \rightarrow \ket{j,0}$ ($j=0,1$). For the bath, weak polaron dressing ($1 - B^2 \ll 1$) suppresses transverse and cross fluctuation terms (SM, Sec.~III~\cite{SM}), leaving the non-Markovian (NM) longitudinal channel
\begin{equation}
\mathcal{K}_{\mathrm{ph}}[\hat{\rho}_S(t)] = \int_0^t d\tau \bigl\{ C(\tau)[\tilde{\sigma}_{ee}(t,t-\tau)\hat{\rho}_S(t),\hat{\sigma}_{ee}] + \mathrm{H.c.}\bigr\},
\label{eq:Kph}
\end{equation}
with $\tilde{\sigma}_{ee}(t,s) = \hat{U}_S(t,s)\hat{\sigma}_{ee}\hat{U}_S^\dagger(t,s)$, time-ordered unitary propagator $\hat{U}_S(t,s) = \mathcal{T}\exp[-i\int_s^t \hat{H}_S(t')\,dt']$, and bath correlation function
\begin{multline}
C(\tau) = \int_0^\infty d\omega\, J(\omega)[1 - F(\omega)]^2 \\
\times \left\{[n(\omega) + 1]e^{-i\omega\tau} + n(\omega)e^{i\omega\tau}\right\},
\label{eq:Ctau}
\end{multline}
with spectral density $J(\omega) = \sum_k \lambda_k^2\delta(\omega - \omega_k)$ and Bose occupation $n(\omega) = [\exp(\omega/k_B T) - 1]^{-1}$ at temperature $T$.

Single-qubit rotations suppress real population in the lossy subspace $\mathcal{Q}$ via two-photon-resonant ($\delta = 0$) dispersive driving. Phase-locked drives $\tilde{\Omega}_0(t) = \tilde{\Omega}_{\mathrm{tot}}(t)\sin(\vartheta/2)e^{i\phi_0}$ and $\tilde{\Omega}_1(t) = \tilde{\Omega}_{\mathrm{tot}}(t)\cos(\vartheta/2)e^{i\phi_1}$ share a smooth envelope $\tilde{\Omega}_{\mathrm{tot}}(t) = B\Omega_{\mathrm{tot}}(t) \sim \sin^2(\pi t/t_{\mathrm{gate}})$ with mixing angle $\vartheta$ and phases $\phi_{0,1}$. In the dispersive regime ($|\tilde{\Delta}_e| > \tilde{\Omega}_{\mathrm{tot}}(t)$, $|\Delta_c| \gg \tilde{g}$), second-order Schrieffer--Wolff projection onto $\mathcal{P}$ yields a dark--bright Raman gate~\cite{Press2008,Yale2016} with effective Hamiltonian and logical unitary (SM, Sec.~IV~\cite{SM})
\begin{equation}
\hat{H}_{\mathrm{eff}}(t) = -\frac{\tilde{\Omega}_{\mathrm{tot}}^2(t)}{4\tilde{\Delta}}\ket{b}\bra{b},\quad
\hat{U}_L = \hat{I}_L - (1 - e^{i\Theta_{\mathrm{targ}}})\ket{b}\bra{b},
\label{eq:H_eff}
\end{equation}
where $\hat{I}_L$ is the logical identity, $\tilde{\Delta} \simeq \tilde{\Delta}_e - 2\tilde{g}^2\Delta_c^{-1}$ (retaining finite-$\kappa$ damping numerically~\cite{SM}), and $\ket{b} = \sin(\vartheta/2)e^{-i\phi_0}\ket{0}_L + \cos(\vartheta/2)e^{-i\phi_1}\ket{1}_L$ is the bright state (leaving the orthogonal dark state uncoupled). Here, $(\vartheta,\phi_0 - \phi_1)$ set the Bloch rotation axis while dressed-eigenvalue inversion calibrates $\Omega_{\mathrm{tot}}(t)$ for target angle $\Theta_{\mathrm{targ}} \simeq \int_0^{t_{\mathrm{gate}}}[\tilde{\Omega}_{\mathrm{tot}}^2(t)/(4\tilde{\Delta})]\,dt$; all gate fidelities below are computed numerically from the full master equation [Eq.~\eqref{eq:tcl2_me}].

\begin{figure*}[t]
\centering
\includegraphics{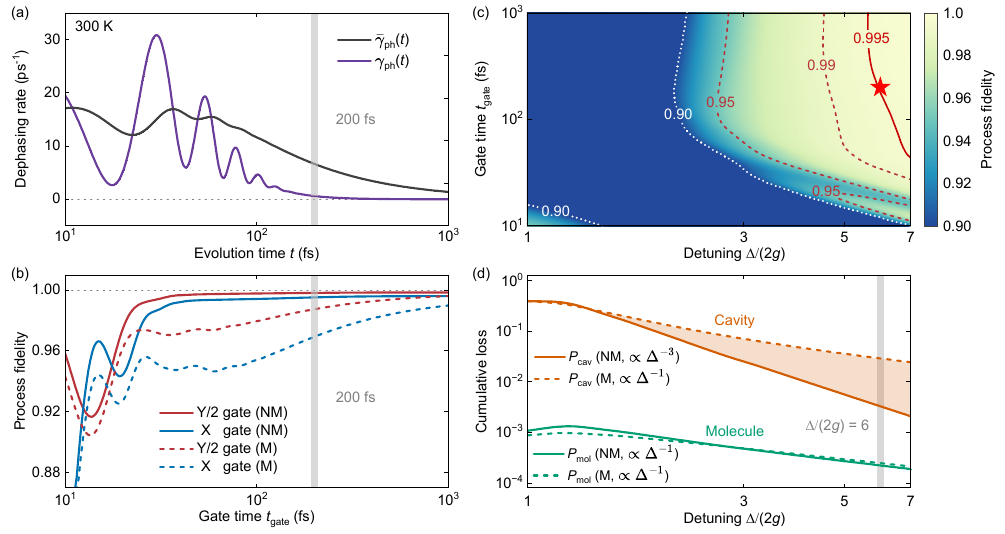}
\caption{Suppression of phonon dephasing and cavity loss via memory cancellation and coherent dispersive driving at $T = 300\text{ K}$ [benchmark parameters: $\kappa = 2g = 80\text{ meV}$, $\gamma_e = 2\gamma_j = 66\,\mu\text{eV}$, and VPT factors $B = 0.962$, $R = -36.7\text{ meV}$ for the structured phonon bath $J(\omega)$; SM, Secs.~II and V~\cite{SM}]. (a) Instantaneous pure-dephasing rate $\gamma_{\mathrm{ph}}(t)$ (purple) and time-averaged rate $\bar{\gamma}_{\mathrm{ph}}(t) = t^{-1}\int_0^t\gamma_{\mathrm{ph}}(t')\,dt'$ (dark gray) versus evolution time $t$. (b) Process fidelity $\mathcal{F}$ of $\mathrm{Y}/2$ (red) and $\mathrm{X}$ (blue) gates versus gate duration $t_{\mathrm{gate}}$ at $\Delta/(2g) = 6$ for non-Markovian (NM, solid) and Markovian (M, dashed) dynamics. (c) Two-dimensional NM $\mathrm{X}$-gate process-fidelity map $\mathcal{F}_{\mathrm{X}}[\Delta/(2g), t_{\mathrm{gate}}]$, with iso-fidelity contours at $0.90$ (white dotted), $0.95$ and $0.99$ (red dashed), and $0.995$ (red solid); the red star marks $[\Delta/(2g) = 6,\, t_{\mathrm{gate}} = 200\text{ fs}]$ ($\Delta = 480\text{ meV}$). (d) Log--log cumulative cavity loss $P_{\mathrm{cav}} = \kappa\int_0^{t_{\mathrm{gate}}}\langle \hat{a}^\dagger\hat{a}\rangle\,dt$ (orange) and molecular loss $P_{\mathrm{mol}} = \gamma_e\int_0^{t_{\mathrm{gate}}}\langle\hat{\sigma}_{ee}\rangle\,dt$ (green)---representing mean jump counts for the $\mathrm{X}$ gate initialized in $\ket{0}_L$---versus $\Delta/(2g)$ at $t_{\mathrm{gate}} = 200\text{ fs}$ under NM (solid) and M (dashed) evolution; orange shading highlights the asymptotic $\Delta^{-3}$ versus $\Delta^{-1}$ NM cavity-loss suppression (fitted slopes in SM~\cite{SM}). Vertical gray bars mark $200\text{ fs}$ in (a),(b) and $\Delta/(2g) = 6$ in (d).}
\label{fig:2}
\end{figure*}

We next evaluate room-temperature ($T = 300\text{ K}$) gate performance. At the strong-coupling onset $\kappa = 2g$ ($\gamma_e \ll g, \kappa$), tuning the cavity to the molecular transition ($\omega_{\mathrm{cav}} \approx \omega_e - \omega_0$) sets a common bare detuning $\Delta_c = \Delta_e \equiv \Delta$, while $J(\omega)$ combines a super-Ohmic acoustic host with an intramolecular vibration (SM, Sec.~V~\cite{SM}). In this bath, pure dephasing is confined to transient phonon dressing: the instantaneous rate $\gamma_{\mathrm{ph}}(t) = \int_0^t \mathrm{Re}[C(\tau)]\,d\tau$ spikes to $\sim 31\text{ ps}^{-1}$ near $30\text{ fs}$, whereas vibrational rephasing and vanishing zero-frequency weight [$\gamma_{\mathrm{ph}}(\infty) = 0$] suppress it fiftyfold by $t = 200\text{ fs}$ [Fig.~\ref{fig:2}(a)]. Free optical coherence ($\propto e^{-\bar{\gamma}_{\mathrm{ph}}(t)t}$) thus saturates, leaving $\bar{\gamma}_{\mathrm{ph}}(t) \propto t^{-1}$.

This transient dressing window sets the characteristic timescale for coherent Raman control, which we probe via population inversion ($\mathrm{X}$, $\Theta_{\mathrm{targ}} = \pi$) and equal-superposition preparation ($\mathrm{Y}/2$, $\Theta_{\mathrm{targ}} = \pi/2$) using the unpostselected process fidelity $\mathcal{F}$ on $\mathcal{P}$ (SM, Sec.~V~\cite{SM}). Pulses shorter than this window interrupt vibrational rephasing and drive nonadiabatic leakage into $\mathcal{Q}$, whereas smooth pulses with $t_{\mathrm{gate}} \gtrsim 200\text{ fs}$ preserve adiabaticity while completing memory cancellation, sustaining dispersive NM fidelities above $0.995$ [$\mathcal{F}_{\mathrm{X}} = 0.9953$, $\mathcal{F}_{\mathrm{Y}/2} = 0.9982$ at $t_{\mathrm{gate}} = 200\text{ fs}$, $\Delta/(2g) = 6$; Fig.~\ref{fig:2}(b)]. Conversely, replacing $\mathcal{K}_{\mathrm{ph}}$ with Markovian (M) dephasing $\Gamma_{\mathrm{ph}}^{\mathrm{M}}\mathcal{D}[\hat{\sigma}_{ee}]$ [$\Gamma_{\mathrm{ph}}^{\mathrm{M}} = 2\bar{\gamma}_{\mathrm{ph}}(t_{\mathrm{gate}})$, matching gate-averaged dephasing] converts the early dressing burst into constant irreversible scattering, imposing an error $\propto \bar{\gamma}_{\mathrm{ph}}(t_{\mathrm{gate}}) \propto t_{\mathrm{gate}}^{-1}$ at fixed $\Theta_{\mathrm{targ}}$ that delays $\mathcal{F} > 0.99$ to picosecond durations.

Detuning governs how the gate evades heavy cavity loss. Near resonance [$\Delta/(2g) \lesssim 3$], cavity hybridization drains logical population; detuning beyond the vibrational bandwidth at $t_{\mathrm{gate}} \gtrsim 200\text{ fs}$ suppresses this decay under NM dynamics, sustaining $\mathcal{F}_{\mathrm{X}} > 0.995$ [Fig.~\ref{fig:2}(c)]. At $[\Delta/(2g) = 6,\, t_{\mathrm{gate}} = 200\text{ fs}]$, $\mathcal{F}_{\mathrm{X}}$ approaches the $\kappa = 0$ limit ($0.9984$), whereas M dynamics stalls at $0.969$ [Fig.~\ref{fig:2}(b)]. This gap stems from the detuning scaling of virtual excitations under joint detuning ($\Delta_c = \Delta_e = \Delta$ at fixed $g,\kappa$) and fixed rotation angle ($\tilde{\Omega}_{\mathrm{tot}}^2 \propto \Delta$): NM evolution preserves virtual-state coherence, so second-order cavity occupation $\langle \hat{a}^\dagger\hat{a}\rangle \propto \tilde{\Omega}_{\mathrm{tot}}^2\tilde{g}^2/\Delta^4$ suppresses cumulative cavity loss asymptotically as $P_{\mathrm{cav}} \propto \Delta^{-3}$ ($3.2\times 10^{-3}$ at $\Delta/(2g) = 6$), while first-order molecular loss $P_{\mathrm{mol}} \propto \langle\hat{\sigma}_{ee}\rangle \propto \Delta^{-1}$ stays over an order of magnitude smaller, so cavity decay dominates the residual error [Fig.~\ref{fig:2}(d); fitted slopes in SM~\cite{SM}]. Conversely, white-noise M dephasing scatters virtual dressing into incoherent $\ket{e,0}$ population ($\propto \tilde{\Omega}_{\mathrm{tot}}^2/\Delta^2 \propto \Delta^{-1}$)---analogous to overestimating off-resonant phonon-assisted cavity feeding~\cite{Kaer2010,Roy2011}---degrading $P_{\mathrm{cav}}$ asymptotically to $\Delta^{-1}$ and inflating cavity loss ninefold.

Practical control also requires delivering far-detuned pulses into the cavity without significant waveform distortion or excessive laser power. In single-mode temporal coupled-mode theory (TCMT; SM, Sec.~VI~\cite{SM}), the local field envelope is $E_{\mathrm{loc}}(t) = E_{\mathrm{in}}(t) + E_{\mathrm{cav}}(t)$, where the cavity field $E_{\mathrm{cav}}(t)$ driven by incident field $E_{\mathrm{in}}(t)$ obeys
\begin{equation}
\frac{dE_{\mathrm{cav}}(t)}{dt} = -\left(\frac{\kappa}{2} + i\Delta_c\right)E_{\mathrm{cav}}(t) + \frac{\kappa}{2} f_{\mathrm{res}} E_{\mathrm{in}}(t),
\label{eq:tcmt}
\end{equation}
with photon lifetime $\tau_{\mathrm{cav}} = \kappa^{-1}$ and resonant ($\Delta_c = 0$) cavity field enhancement $f_{\mathrm{res}}$, where $|f_{\mathrm{res}}|^2 \propto (\kappa V_{\mathrm{eff}})^{-1}$ for effective mode volume $V_{\mathrm{eff}}$ at fixed radiative efficiency~\cite{Sauvan2013,Tang2024}. For far-detuned driving ($|\Delta_c| \gg \kappa/2,\, t_{\mathrm{gate}}^{-1}$), $E_{\mathrm{cav}}(t)$ follows $E_{\mathrm{in}}(t)$ dispersively, retaining the Lorentzian-wing fraction $[\kappa/(2\Delta_c)]^2$ of $|f_{\mathrm{res}}|^2$. When $|E_{\mathrm{cav}}| \gg |E_{\mathrm{in}}|$, the off-resonant intensity enhancement scales as $|E_{\mathrm{loc}}/E_{\mathrm{in}}|^2 \propto \kappa/(V_{\mathrm{eff}}\Delta_c^2)$: a broad linewidth $\kappa$ thus boosts off-resonant field delivery while damping ring-down within $\tau_{\mathrm{cav}} \ll t_{\mathrm{gate}}$.

\begin{figure}[t]
\centering
\includegraphics{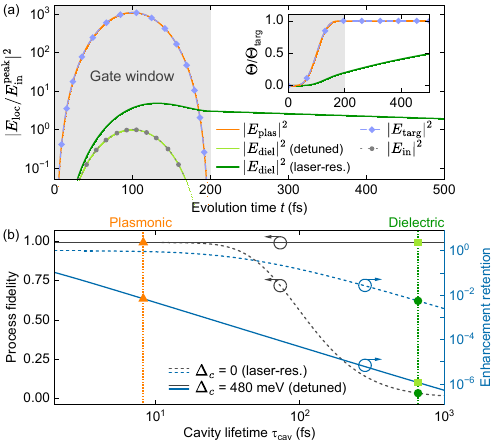}
\caption{Nearly distortion-free sub-picosecond pulse delivery in broadband plasmonic versus high-$Q$ dielectric cavities for the benchmark $\mathrm{X}$ gate ($T = 300\text{ K}$, $t_{\mathrm{gate}} = 200\text{ fs}$, $\Delta_e = 480\text{ meV}$). (a) Normalized local intensities $|E_{\mathrm{loc}}(t)/E_{\mathrm{in}}^{\mathrm{peak}}|^2$ for the plasmonic nanocavity (orange; $\kappa = 80\text{ meV}$, $f_{\mathrm{res}} = 400$, $\Delta_c = \Delta_e$) and dielectric cavity ($\kappa = 1\text{ meV}$, $f_{\mathrm{res}} = 25$) under detuned (light green, $\Delta_c = \Delta_e$) and laser-resonant (dark green, $\Delta_c = 0$) driving, alongside the peak-matched undistorted target (blue dashed, diamonds) and incident envelope (gray dotted, circles, overlapping the detuned dielectric trace); gray shading marks the gate window [inset: accumulated rotation $\Theta(t)/\Theta_{\mathrm{targ}}$ for calibrated total pulse area including post-pulse ring-down]. (b) Process fidelity $\mathcal{F}_{\mathrm{X}}$ (black, left axis) and enhancement retention $\bar{F}_{\mathrm{cav}}/|f_{\mathrm{res}}|^2$ [blue, right axis; $\bar{F}_{\mathrm{cav}} = \int_0^{t_{\mathrm{gate}}} |E_{\mathrm{loc}}|^2\,dt/\int_0^{t_{\mathrm{gate}}} |E_{\mathrm{in}}|^2\,dt$] versus cavity lifetime $\tau_{\mathrm{cav}}$ at constant $V_{\mathrm{eff}}$ for $\Delta_c = 0$ (dashed) and $\Delta_c = \Delta_e$ (solid), with internal master-equation parameters fixed to Fig.~\ref{fig:2}; vertical dotted lines mark the plasmonic ($8.2\text{ fs}$, orange triangles) and dielectric ($658\text{ fs}$; light green squares, detuned; dark green circles, laser-resonant) lifetimes.}
\label{fig:3}
\end{figure}

A plasmonic nanocavity naturally combines this broad $\kappa$ with deep-subwavelength $V_{\mathrm{eff}}$~\cite{Schuller2010}. For the benchmark $\mathrm{X}$ gate, it retains $>10^3$ off-resonant intensity enhancement while delivering a nearly distortion-free target envelope within $t_{\mathrm{gate}}$ [Fig.~\ref{fig:3}(a)]. For a typical dipole $\mu \approx 10\text{ D}$~\cite{Chikkaraddy2018}, this lowers the single-arm incident fluence from $\sim 6.4\text{ mJ/cm}^2$ in free space to $\sim 6\,\mu\text{J/cm}^2$, avoiding wide-area multiphoton photodamage~\cite{Kukura2007,Eggeling1998,Toninelli2021} and staying well below reported metallic damage benchmarks~\cite{Werner2011,Benz2016,Lombardi2018} (SM, Sec.~VI~\cite{SM}). Conversely, under the same $E_{\mathrm{in}}(t)$, a narrowband high-$Q$ dielectric cavity ($\tau_{\mathrm{cav}} > t_{\mathrm{gate}}$) blocks off-resonant build-up ($E_{\mathrm{loc}} \approx E_{\mathrm{in}}$); even on laser resonance ($\Delta_c = 0$) with calibrated total pulse area, slow charging limits the in-gate rotation to $\approx 20\%$ of $\Theta_{\mathrm{targ}}$ and leaves a picosecond ring-down tail [Fig.~\ref{fig:3}(a), inset].

Even after recalibrating the incident amplitude, cavity lifetime imposes a fundamental trade-off between waveform fidelity and field enhancement. Isolating external TCMT filtering at constant $V_{\mathrm{eff}}$, far-detuned driving ($\Delta_c = \Delta_e$) maintains $\mathcal{F}_{\mathrm{X}} \approx 0.995$ across $\tau_{\mathrm{cav}}$ via dispersive following ($|\Delta_c|^{-1} \ll t_{\mathrm{gate}}$), yet Lorentzian-wing mismatch degrades the enhancement retention $\bar{F}_{\mathrm{cav}}/|f_{\mathrm{res}}|^2$ as $\tau_{\mathrm{cav}}^{-2}$, dropping by over three orders of magnitude toward dielectric lifetimes [Fig.~\ref{fig:3}(b)]. Conversely, laser-resonant driving ($\Delta_c = 0$) preserves high fidelity only for $\tau_{\mathrm{cav}} \lesssim 20\text{ fs}$, beyond which charging lag and ring-down distort the pulse and collapse $\mathcal{F}_{\mathrm{X}}$, confirming that ultrafast cavity lifetimes are essential for nearly distortion-free, strongly enhanced control.

\begin{figure}[t]
\centering
\includegraphics{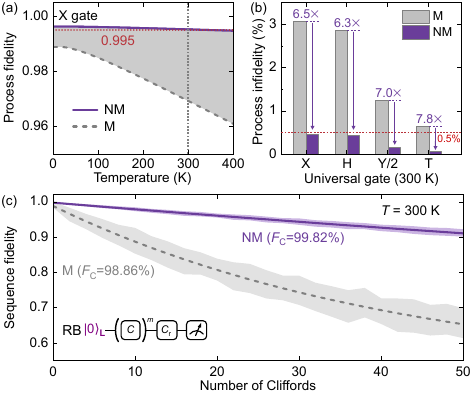}
\caption{Thermal robustness, universal single-qubit performance, and multi-gate composability ($t_{\mathrm{gate}} = 200\text{ fs}$, $\Delta/(2g) = 6$). (a) $\mathrm{X}$-gate process fidelity $\mathcal{F}_{\mathrm{X}}$ versus temperature ($1\text{--}400\text{ K}$) under NM (purple solid) and M (gray dashed) evolution; gray shading highlights the NM fidelity gain, with $\mathcal{F}_{\mathrm{X}} = 0.995$ (red dotted) and $300\text{ K}$ (gray dotted) marked. (b) Process infidelity $1 - \mathcal{F}$ at $300\text{ K}$ across $\{\mathrm{X}, \mathrm{H}, \mathrm{Y}/2, \mathrm{T}\}$ for NM (purple bars) and M (gray bars) dynamics, showing M-to-NM error-reduction factors ($6.3\times\text{--}7.8\times$) and the $0.5\%$ reference level (red dotted). (c) Single-qubit Clifford randomized benchmarking (RB) at $300\text{ K}$ over $100$ random sequences (up to $m = 50$ Cliffords), showing mean sequence fidelity $F_{\mathrm{RB}}(m)$ (shaded bands: $\pm 1$ standard deviation) and exponential fits $F_{\mathrm{RB}}(m) = A p^m + 0.5$ for NM (purple solid, $F_{\mathrm{C}} = 99.82\%$) and M (gray dashed, $F_{\mathrm{C}} = 98.86\%$) [inset: RB circuit initialized in $\ket{0}_L$].}
\label{fig:4}
\end{figure}

This dispersive NM mechanism renders the $\mathrm{X}$ gate thermally robust across $1\text{--}400\text{ K}$. Even as $T \to 1\text{ K}$, zero-point phonon emission [the $+1$ term in Eq.~\eqref{eq:Ctau}] drives a sub-picosecond sideband coherence drop~\cite{Krummheuer2002}, keeping $\Gamma_{\mathrm{ph}}^{\mathrm{M}}(1\text{ K})$ finite. Under red-detuned Raman driving ($\tilde{\Delta} > 0$), however, real excitation into $\ket{e,0}$ requires absorbing bath energy $\approx \tilde{\Delta}$; NM evolution enforces both the phonon spectral cutoff [$J(\tilde{\Delta}) \approx 0$] and detailed balance [$n(\tilde{\Delta}) \to 0$], holding $\mathcal{F}_{\mathrm{X}}^{\mathrm{NM}}(1\text{ K}) = 0.9963$ near the phonon-free ($\mathcal{K}_{\mathrm{ph}} = 0$) cavity limit ($0.9967$) [Fig.~\ref{fig:4}(a)]. Conversely, white-noise M dephasing violates both constraints~\cite{Kaer2010,McCutcheon2011,Nazir2016}, spuriously scattering virtual excitations into $\ket{e,0}$ even at $1\text{ K}$ [$\mathcal{F}_{\mathrm{X}}^{\mathrm{M}}(1\text{ K}) = 0.9890$; SM, Secs.~III and V~\cite{SM}]. Up to $400\text{ K}$, the high-frequency molecular mode stays nearly frozen, keeping $B$ virtually constant, while dispersive driving (mean $\langle\hat{\sigma}_{ee}\rangle \sim 1\%$) and $200\text{ fs}$ memory cancellation suppress thermal acoustic dephasing, sustaining $\mathcal{F}_{\mathrm{X}}^{\mathrm{NM}} \approx 0.995$ whereas $\mathcal{F}_{\mathrm{X}}^{\mathrm{M}}$ drops to $0.961$.

Beyond the $\mathrm{X}$ gate, this protection extends to arbitrary Bloch-sphere rotations, realizing a universal single-qubit gate set. Because spectral-cutoff decoupling and $200\text{ fs}$ memory cancellation govern virtual excitation of $\mathcal{Q}$ independently of rotation axis, while smaller target angles $\Theta_{\mathrm{targ}}$ incur weaker integrated virtual occupation and cavity loss, NM process infidelities $1 - \mathcal{F}$ across $\{\mathrm{X}, \mathrm{H}, \mathrm{Y}/2, \mathrm{T}\}$ at $300\text{ K}$ stay below $0.5\%$ ($<0.1\%$ for $\mathrm{T}$), reducing errors by $6.3\times\text{--}7.8\times$ relative to M dynamics [Fig.~\ref{fig:4}(b); Figs.~S3 and S5~\cite{SM}].

Deep circuit execution further requires that vibrational memory not compound errors across consecutive gates. Because phonon rephasing completes within each $200\text{ fs}$ pulse, continuous $300\text{ K}$ single-qubit Clifford randomized benchmarking (RB)~\cite{Chow2009,Magesan2011,SM} without intergate bath resets exhibits a single-exponential decay $F_{\mathrm{RB}}(m) = A p^m + 0.5$ (depolarizing parameter $p$) up to $m = 50$ random native gates (followed by a recovery gate; optical readout in SM~\cite{Bayliss2020,SM}), showing no observable nonexponential memory buildup over the simulated depth~\cite{FigueroaRomero2021,Brillant2025} [Fig.~\ref{fig:4}(c)]. The resulting average Clifford fidelity reaches $F_{\mathrm{C}} = (1 + p)/2 = 99.82\%$ under NM evolution versus $98.86\%$ in the M limit---a $\sim 6.5$-fold error reduction, with $F_{\mathrm{C}} > \mathcal{F}_{\mathrm{X}}$ reflecting state versus process averaging and the smaller mean Clifford angle. Moreover, because ultrafast cavity damping ($\tau_{\mathrm{cav}} \ll t_{\mathrm{gate}}$) suppresses interpulse ring-down, filtering all $m + 1$ pulses through Eq.~\eqref{eq:tcmt} shifts $F_{\mathrm{C}}$ by $<0.02$ percentage points (SM, Sec.~V~\cite{SM}), confirming negligible optical crosstalk and dispersion.

In summary, we have shown how far-detuned stimulated Raman control resolves the conflict between ultrafast driving and plasmonic dissipation for a cavity-coupled $\Lambda$-type molecule at room temperature. Under non-Markovian dynamics, smooth sub-picosecond pulses exceeding the phonon-rephasing time complete memory cancellation without nonadiabatic leakage, whereas far-red detuning $\Delta$ beyond cavity coupling $g$ and the vibrational bandwidth suppresses phonon-assisted excitation via the spectral cutoff and detailed balance. Preserving virtual-state coherence yields $\Delta^{-3}$ cavity-loss suppression at fixed rotation angle, avoiding the slower $\Delta^{-1}$ scaling from Markovian dephasing into real excited states. Concurrently, for cavity detuning $|\Delta_c| \gg \kappa/2,\, t_{\mathrm{gate}}^{-1}$ and lifetime $\tau_{\mathrm{cav}} \ll t_{\mathrm{gate}}$, off-resonant intensity enhancement scales as $\kappa/(V_{\mathrm{eff}}\Delta_c^2)$ at fixed radiative efficiency, turning broad linewidth $\kappa$ and subwavelength mode volume $V_{\mathrm{eff}}$ into nearly distortion-free pulse delivery below damage thresholds, outperforming narrowband high-$Q$ dielectric cavities in this broadband sub-picosecond regime. Together, these mechanisms sustain thermally robust universal single-qubit gates ($1\text{--}400\text{ K}$) and composable $300\text{ K}$ sequences with negligible memory buildup or ring-down crosstalk. Relying on general spectral-cutoff and cavity-lifetime scales, this scheme can extend to other solid-state $\Lambda$-type emitters as a room-temperature single-qubit building block for hybrid nanophotonic and plasmon-mediated multi-qubit architectures.

\clearpage
\onecolumngrid
\phantomsection
\pdfbookmark[0]{Supplemental Material}{sec:SM}

\begin{center}
{\large\bfseries Supplemental Material for ``Sub-Picosecond Single-Qubit Raman Control in a Room-Temperature Plasmonic Nanocavity''}\\[10pt]
Yue You, Xiao-Jing Du, Jun He, and Zhong-Jian Yang\textsuperscript{*}\\
{\itshape\small Hunan Key Laboratory of Nanophotonics and Devices, School of Physics, Central South University, Changsha 410083, China}\\[4pt]
{\small (Dated: \today)}
\end{center}
\vspace{6pt}

\setcounter{secnumdepth}{2}
\setcounter{section}{0}
\setcounter{subsection}{0}
\setcounter{equation}{0}
\setcounter{figure}{0}
\setcounter{table}{0}
\renewcommand{\thesection}{\Roman{section}}
\renewcommand{\thesubsection}{\Alph{subsection}}
\renewcommand{\theequation}{S\arabic{equation}}
\renewcommand{\thefigure}{S\arabic{figure}}
\renewcommand{\thetable}{S\arabic{table}}
\renewcommand{\theHsection}{S\Roman{section}}
\renewcommand{\theHsubsection}{S\Roman{section}.\Alph{subsection}}
\renewcommand{\theHequation}{S\arabic{equation}}
\renewcommand{\theHfigure}{S\arabic{figure}}
\renewcommand{\theHtable}{S\arabic{table}}
\renewcommand{\bibnumfmt}[1]{[S#1]}
\renewcommand{\citenumfont}[1]{S#1}

\section{Rotating-Frame Hamiltonian, Selection Rules, and RWA}
\label{sec:rwa}

We consider a single $\Lambda$-type molecule with ground qubit states $\{\ket{0},\ket{1}\}$ and electronic excited state $\ket{e}$ (eigenfrequencies $\omega_0, \omega_1, \omega_e$) coupled to a plasmonic nanocavity mode (bosonic annihilation operator $\hat{a}$, frequency $\omega_{\mathrm{cav}}$, total energy decay rate $\kappa$) and a bosonic phonon bath (annihilation operators $\hat{b}_k$ of mode frequencies $\omega_k$). Two phase-locked laser pulses of gate duration $t_{\mathrm{gate}} = 200\text{ fs}$ and carrier frequencies $\nu_0$ and $\nu_1$ drive the $\ket{0}\leftrightarrow\ket{e}$ and $\ket{1}\leftrightarrow\ket{e}$ transitions, respectively, while the cavity mode couples symmetrically to both optical transitions with vacuum Rabi strength $g$. For our $t_{\mathrm{gate}} = 200\text{ fs}$ pulse ($\sin^2$ field envelope, intensity spectral FWHM $\hbar\Delta\omega_{\mathrm{FWHM}} \approx 30\text{ meV}$), independent control of the two complex drives $\Omega_0(t)$ and $\Omega_1(t)$ without cross-channel leakage requires orthogonal optical transition selection rules (e.g., orthogonal $\sigma_\pm$ circular polarizations or orthogonal unit transition dipole vectors $\hat{d}_{e0}\perp\hat{d}_{e1}$ coupled symmetrically to degenerate orthogonal dipolar modes of a cylindrically symmetric plasmonic nanogap sharing identical $\omega_{\mathrm{cav}}$, $\kappa$, and $g$, so that within the single-excitation manifold and external linear filtering each channel obeys the same single-mode response)~\cite{Press2008_S,Arroyo2014_S,You2025_S}, rather than a purely single-axis dipole sharing the same linear polarization. Throughout this Supplemental Material, analytical expressions are written in natural units ($\hbar = 1$), while numerical frequencies and rates are converted via $\hbar \approx 658.2\text{ meV}\cdot\text{fs}$ into energy ($\mathrm{meV}$) or inverse-time ($\mathrm{ps}^{-1}$) units. In the laboratory frame, the total Hamiltonian is
\begin{equation}
\hat{H}_{\mathrm{lab}}(t) = \hat{H}_0 + \hat{H}_{\mathrm{drive}}(t) + \hat{H}_{\mathrm{cav}} + \hat{H}_{\mathrm{ph}} + \hat{H}_{e\text{-ph}},
\end{equation}
where
\begin{align}
\hat{H}_0 &= \sum_{x \in \{0,1,e\}} \omega_x \hat{\sigma}_{xx} + \omega_{\mathrm{cav}} \hat{a}^\dagger\hat{a}, \\
\hat{H}_{\mathrm{drive}}(t) &= \sum_{j=0,1} |\Omega_j(t)|\cos(\nu_j t - \phi_j)\left(\hat{\sigma}_{ej} + \hat{\sigma}_{je}\right), \\
\hat{H}_{\mathrm{cav}} &= g\left(\hat{\sigma}_{e0} + \hat{\sigma}_{e1} + \hat{\sigma}_{0e} + \hat{\sigma}_{1e}\right)\left(\hat{a} + \hat{a}^\dagger\right), \\
\hat{H}_{\mathrm{ph}} + \hat{H}_{e\text{-ph}} &= \sum_k \omega_k \hat{b}_k^\dagger\hat{b}_k + \hat{\sigma}_{ee}\sum_k \lambda_k\left(\hat{b}_k^\dagger + \hat{b}_k\right),
\end{align}
with $\hat{\sigma}_{xx'} \equiv \ket{x}\bra{x'}$, real nonnegative pulse envelopes $|\Omega_j(t)|$, optical phases $\phi_j$, complex Rabi amplitudes $\Omega_j(t) \equiv |\Omega_j(t)|e^{i\phi_j}$ ($j\in\{0,1\}$), and real electron-phonon coupling strengths $\lambda_k$; because the near-degenerate ground sublevels $\ket{0}$ and $\ket{1}$ reside on a common electronic potential energy surface with shared equilibrium nuclear coordinates, the electron-phonon coupling acts solely on $\hat{\sigma}_{ee}$.

To eliminate the optical carrier frequencies, we apply the rotating-frame unitary transformation $\hat{U}_R(t) = \exp(-i\hat{H}_R t)$ with generator
\begin{equation}
\hat{H}_R = \omega_0 \hat{I} + (\nu_0 - \nu_1)\hat{\sigma}_{11} + \nu_0 \hat{\sigma}_{ee} + \nu_1 \hat{a}^\dagger\hat{a},
\end{equation}
where $\hat{I} = \hat{\sigma}_{00} + \hat{\sigma}_{11} + \hat{\sigma}_{ee}$ is the bare molecular identity. In the rotating frame, $\hat{H}_{\mathrm{rot}}(t) = \hat{U}_R^\dagger(t)\hat{H}_{\mathrm{lab}}(t)\hat{U}_R(t) - \hat{H}_R$. In the near-degenerate ground-state regime $|\omega_1 - \omega_0| \ll t_{\mathrm{gate}}^{-1}$ (where at two-photon resonance $|\nu_0 - \nu_1| t_{\mathrm{gate}} \ll 1$, e.g., sub-meV, GHz-scale spin sublevels), the weak residual time dependence $e^{i(\nu_0-\nu_1)t}$ on the $\hat{\sigma}_{e0}\hat{a}$ cavity link is negligible over $200\text{ fs}$. Dropping counter-rotating terms oscillating at $\pm 2\nu_{0,1}$ and $\pm(\nu_0 + \nu_1)$ under the RWA ($\nu_{0,1},\omega_{\mathrm{cav}} \gg g, |\Omega_j|, |\Delta_e|, |\Delta_c|$) directly yields Eq.~(1) of the main text:
\begin{multline}
\hat{H}(t) = \left[\Delta_e + \sum_k \lambda_k(\hat{b}_k^\dagger + \hat{b}_k)\right]\hat{\sigma}_{ee} + \delta\hat{\sigma}_{11} + \Delta_c\hat{a}^\dagger\hat{a} \\
+ \sum_{j=0,1}\left[\left(g\hat{a} + \frac{\Omega_j(t)}{2}\right)\hat{\sigma}_{ej} + \mathrm{H.c.}\right] + \sum_k \omega_k \hat{b}_k^\dagger\hat{b}_k,
\label{eq:S_H_RWA}
\end{multline}
where $\Delta_e = \omega_e - \omega_0 - \nu_0$, $\delta = (\omega_1 - \omega_0) - (\nu_0 - \nu_1)$, and $\Delta_c = \omega_{\mathrm{cav}} - \nu_1$. Note that this convention satisfies $\bra{e,0}\hat{H}(t)\ket{j,0} = \frac{1}{2}\Omega_j(t)$ for $\Omega_j(t) = |\Omega_j(t)|e^{i\phi_j}$. From these detuning definitions, setting two-photon resonance $\delta = 0$ ($\nu_0 - \nu_1 = \omega_1 - \omega_0$) alongside $\Delta_c = \Delta_e \equiv \Delta$ corresponds directly in the laboratory frame to $\omega_{\mathrm{cav}} = \omega_e - \omega_1 \approx \omega_e - \omega_0$, i.e., a plasmonic cavity resonant with the molecular electronic transition (e.g., transition wavelength $\lambda_q \approx 665\text{ nm}$ or $1.86\text{ eV}$) while both phase-locked Raman pulses are tuned equally far to the near-infrared ($\hbar\nu_{0,1} \approx 1.38\text{ eV}$, laser wavelength $\lambda_L \approx 900\text{ nm}$ at $\Delta = 480\text{ meV}$, avoiding Au interband absorption below $\sim 520\text{ nm}$).

In the single-excitation truncation of the molecule-cavity product basis $\ket{x,n}$ ($n\in\{0,1\}$), the five-dimensional Hilbert space partitions into the protected operational qubit subspace $\mathcal{P} = \mathrm{span}\{\ket{0}_L \equiv \ket{0,0},\allowbreak\ket{1}_L \equiv \ket{1,0}\}$ and the dissipative excited subspace $\mathcal{Q} = \mathrm{span}\{\ket{e,0},\ket{0,1},\ket{1,1}\}$ [Fig.~1(b) of the main text]. Ordering the basis as $\{\ket{0,0},\ket{1,0},\ket{e,0},\ket{0,1},\ket{1,1}\}$, the system part of Eq.~\eqref{eq:S_H_RWA} takes the matrix form
\begin{equation}
H_{\mathrm{RWA}}(t) =
\begin{pmatrix}
0 & 0 & \frac{\Omega_0^*(t)}{2} & 0 & 0 \\
0 & \delta & \frac{\Omega_1^*(t)}{2} & 0 & 0 \\
\frac{\Omega_0(t)}{2} & \frac{\Omega_1(t)}{2} & \Delta_e & g & g \\
0 & 0 & g & \Delta_c & 0 \\
0 & 0 & g & 0 & \delta + \Delta_c
\end{pmatrix}.
\label{eq:S_H_matrix}
\end{equation}
Here both single-photon cavity states $\ket{0,1}$ and $\ket{1,1}$ couple symmetrically to $\ket{e,0}$ with strength $g$ and decay back to $\ket{0,0}$ and $\ket{1,0}$ at rate $\kappa$.

\section{Variational Polaron Transformation}
\label{sec:vpt}

To treat electron-phonon coupling across arbitrary bath correlation timescales without over-dressing sluggish lattice modes, we apply the unitary variational polaron transformation (VPT) $\hat{H}_V(t) = e^{\hat{V}}\hat{H}(t)e^{-\hat{V}}$~\cite{Silbey1984_S,McCutcheon2011_S}, where
\begin{equation}
\hat{V} = \hat{\sigma}_{ee}\hat{\xi}, \qquad
\hat{\xi} = \sum_k \alpha_k(\hat{b}_k^\dagger - \hat{b}_k), \qquad
e^{\pm \hat{V}} = \hat{\sigma}_{00} + \hat{\sigma}_{11} + \hat{\sigma}_{ee}\hat{D}_{\pm},
\end{equation}
with $\hat{D}_{\pm} = e^{\pm\hat{\xi}} = \prod_k \hat{D}(\pm\alpha_k)$, $\hat{D}(\pm\alpha_k) = \exp[\pm\alpha_k(\hat{b}_k^\dagger - \hat{b}_k)]$, and real variational displacements $\alpha_k = f_k/\omega_k$ parameterized by variational displacement couplings $f_k = \lambda_k F(\omega_k)$ [with displacement fraction $F(\omega)$ in Eq.~\eqref{eq:S_Fomega}], leaving the logical subspace $\mathcal{P}$ untouched. Using $\hat{D}_+ \hat{b}_k \hat{D}_- = \hat{b}_k - \alpha_k$, the transformed Hamiltonian separates as
\begin{equation}
\hat{H}_V(t) = \hat{H}_S(t) + \sum_k \omega_k \hat{b}_k^\dagger\hat{b}_k + \hat{H}_I(t),
\end{equation}
where the thermal expectation value $B = \langle e^{\pm\hat{\xi}}\rangle_{\mathrm{th}} = \langle \hat{D}_{\pm}\rangle_{\mathrm{th}} = \exp\left[-\frac{1}{2}\sum_k \alpha_k^2\coth(\beta\omega_k/2)\right]$---evaluated via $\langle\cdots\rangle_{\mathrm{th}} = \mathrm{Tr}_{\mathrm{ph}}(\cdots\hat{\rho}_{\mathrm{ph}})$ over the equilibrium phonon state $\hat{\rho}_{\mathrm{ph}} = e^{-\beta\sum_k\omega_k\hat{b}_k^\dagger\hat{b}_k}/Z_{\mathrm{ph}}$, with partition function $Z_{\mathrm{ph}} = \mathrm{Tr}_{\mathrm{ph}}(e^{-\beta\sum_k\omega_k\hat{b}_k^\dagger\hat{b}_k})$, inverse temperature $\beta = 1/(k_B T)$, Boltzmann constant $k_B$, and temperature $T$---is absorbed into $\hat{H}_S(t)$ so that $\langle\hat{H}_I(t)\rangle_{\mathrm{th}} = 0$. The renormalized system Hamiltonian is
\begin{equation}
\hat{H}_S(t) = \tilde{\Delta}_e \hat{\sigma}_{ee} + \delta\hat{\sigma}_{11} + \Delta_c\hat{a}^\dagger\hat{a} + \left[\tilde{g}(\hat{\sigma}_{e0} + \hat{\sigma}_{e1})\hat{a} + \sum_{j=0,1}\frac{\tilde{\Omega}_j(t)}{2}\hat{\sigma}_{ej} + \mathrm{H.c.}\right],
\end{equation}
with $\tilde{\Delta}_e = \Delta_e + R$, polaron redshift $R = \sum_k \omega_k^{-1} f_k(f_k - 2\lambda_k) < 0$ [for $0 < F(\omega) \le 1$], $\tilde{g} = Bg$, and $\tilde{\Omega}_j(t) = B\Omega_j(t)$. Notice that because $\hat{V}$ acts exclusively on $\ket{e}$ (i.e., solely on $\ket{e,0}$ within the single-excitation manifold), the two-photon ground-state detuning $\delta$ receives no polaron shift ($R$ shifts only $\ket{e,0}$). The residual system-bath interaction reads
\begin{equation}
\hat{H}_I(t) = \hat{\sigma}_{ee}\sum_k (\lambda_k - f_k)(\hat{b}_k^\dagger + \hat{b}_k) + \hat{X}(t)\hat{B}_x + \hat{Y}(t)\hat{B}_y,
\label{eq:S_HI}
\end{equation}
where $\hat{B}_x = \frac{1}{2}(\hat{D}_+ + \hat{D}_- - 2B)$ and $\hat{B}_y = \frac{1}{2i}(\hat{D}_+ - \hat{D}_-)$ are zero-mean transverse bath fluctuation operators, and
\begin{align}
\hat{X}(t) &= g\left[(\hat{\sigma}_{e0} + \hat{\sigma}_{e1})\hat{a} + \hat{a}^\dagger(\hat{\sigma}_{0e} + \hat{\sigma}_{1e})\right] + \sum_{j=0,1}\left(\frac{\Omega_j(t)}{2}\hat{\sigma}_{ej} + \mathrm{H.c.}\right), \\
\hat{Y}(t) &= i\,g\left[(\hat{\sigma}_{e0} + \hat{\sigma}_{e1})\hat{a} - \hat{a}^\dagger(\hat{\sigma}_{0e} + \hat{\sigma}_{1e})\right] + i\sum_{j=0,1}\left(\frac{\Omega_j(t)}{2}\hat{\sigma}_{ej} - \mathrm{H.c.}\right).
\end{align}

\begin{figure}[htbp]
\centering
\includegraphics[width=0.95\columnwidth]{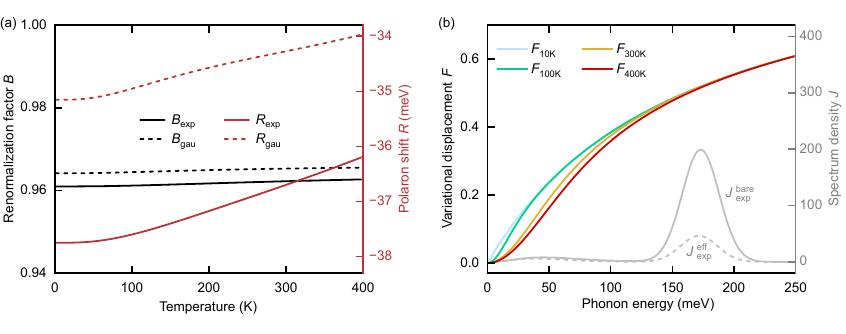}
\caption{Self-consistent VPT renormalization confirms weak overall electron-phonon dressing ($B > 0.96$) and strong attenuation of thermally active bath modes across $1\text{--}400\text{ K}$. (a) Renormalization factor $B(T)$ (black, left axis) and polaron shift $R(T)$ (red, right axis) versus temperature for exponential ($B_{\mathrm{exp}}, R_{\mathrm{exp}}$, solid) and Gaussian ($B_{\mathrm{gau}}, R_{\mathrm{gau}}$, dashed; Sec.~\ref{sec:params_qpt}) low-energy cutoffs ($B = 0.962$, $R = -36.7\text{ meV}$ at $300\text{ K}$ for the exponential cutoff). (b) Variational displacement fraction $F(\omega)$ at $T = 10, 100, 300, 400\text{ K}$ (left axis) alongside bare and renormalized spectral densities $J_{\mathrm{exp}}^{\mathrm{bare}}(\omega)$ (solid gray) and $J_{\mathrm{exp}}^{\mathrm{eff}}(\omega) = [1 - F(\omega)]^2 J_{\mathrm{exp}}^{\mathrm{bare}}(\omega)$ (dashed gray) at $T = 300\text{ K}$ (in units of $\mathrm{meV}$, right axis).}
\label{fig:S1}
\end{figure}

Writing $f_k = \lambda_k F(\omega_k)$ and introducing the phonon spectral density $J(\omega) = \sum_k \lambda_k^2\delta(\omega - \omega_k)$---which yields the continuum integrals $B = \exp[-\frac{1}{2}\int_0^\infty d\omega\,\omega^{-2} J(\omega)F^2(\omega)\coth(\beta\omega/2)]$ and $R = \int_0^\infty d\omega\,\omega^{-1} J(\omega)F(\omega)[F(\omega) - 2]$---the variational parameters $\{f_k\}$ follow from Feynman--Bogoliubov free-energy minimization~\cite{Silbey1984_S,McCutcheon2011_S}. For a static unbiased two-level reference model with coupling scale $K_{\mathrm{eff}}$ and trial Hamiltonian $\hat{H}_0^{\mathrm{ref}} = \frac{1}{2}R\hat{I}_{\mathrm{ref}} + B K_{\mathrm{eff}}\hat{\sigma}_x^{\mathrm{ref}} + \sum_k \omega_k\hat{b}_k^\dagger\hat{b}_k$ (where $\hat{I}_{\mathrm{ref}}$ and $\hat{\sigma}_x^{\mathrm{ref}}$ denote the identity and Pauli-$x$ operator on the two-level reference subspace, so that both the residual interaction $\hat{H}_I^{\mathrm{ref}}$ and the traceless diagonal remainder $\frac{1}{2}R\hat{\sigma}_z^{\mathrm{ref}}$ satisfy zero expectation value in the unbiased trial state $\hat{H}_0^{\mathrm{ref}}$), minimizing the Bogoliubov free-energy upper bound $A_{\mathrm{FB}} = -k_B T\ln\mathrm{Tr}(e^{-\beta\hat{H}_0^{\mathrm{ref}}}) = \frac{1}{2}R - \allowbreak k_B T\ln[2\cosh(\beta B K_{\mathrm{eff}})] + \allowbreak A_{\mathrm{ph}}$ (with bare phonon free energy $A_{\mathrm{ph}} = -k_B T\ln Z_{\mathrm{ph}}$) via $\partial A_{\mathrm{FB}}/\partial f_k = 0$ gives $f_k/\lambda_k = \{1 + \allowbreak [\omega_k^{-1} B K_{\mathrm{eff}}\tanh(\beta B K_{\mathrm{eff}})]\allowbreak\coth(\beta\omega_k/2)\}^{-1}$. Because our five-level Hamiltonian $\hat{H}_S(t)$ is explicitly time-dependent and far-detuned (with $1 - B \ll 1$ and $K_{\mathrm{eff}} \gg k_B T$), we adopt the conservative static-scale variational ansatz
\begin{equation}
F(\omega) = \frac{1}{1 + \frac{K_{\mathrm{eff}}}{\omega}\coth\left(\frac{\beta\omega}{2}\right)},
\label{eq:S_Fomega}
\end{equation}
setting $K_{\mathrm{eff}} = 4g = 160\text{ meV}$ (matching the characteristic strong-coupling and single-channel peak Rabi scale $\sim 160\text{ meV}$). This provides a conservative upper bound on $F(\omega)$, because the larger transient detuning and driving scale $\sqrt{\tilde{\Delta}_e^2 + \tilde{\Omega}_{\mathrm{tot}}^2} > 480\text{ meV}$ during the pulse only suppresses $F(\omega)$ further. For the structured phonon spectral density $J(\omega)$ defined in Sec.~\ref{sec:params_qpt}, Eq.~\eqref{eq:S_Fomega} gives $F(\omega) < 0.19$ across the thermally active low-energy bath ($\omega < 50\text{ meV}$, with $F = 0.026$ at the acoustic cutoff frequency $\hbar\omega_b = 15\text{ meV}$ and $300\text{ K}$), yielding weak overall polaron dressing ($B > 0.96$ across $1\text{--}400\text{ K}$, with $B = 0.962$ and $R = -36.7\text{ meV}$ at $300\text{ K}$ for the exponential cutoff, and $B = 0.965$, $R = -34.3\text{ meV}$ for the Gaussian cutoff; see Fig.~\ref{fig:S1}). Even near the $173\text{ meV}$ intramolecular mode where $F(\omega) \approx 0.52$ partially displaces the high-frequency oscillator, its Bose--Einstein thermal occupation $n(\omega) = [\exp(\beta\omega) - 1]^{-1}$ is negligible at $300\text{ K}$ ($n \approx 1.2\times 10^{-3}$) and $[1 - F(\omega)]^2$ attenuates the effective spectral peak from $J_{\mathrm{bare}} = 199.1\text{ meV}$ to $J_{\mathrm{eff}} = 46.3\text{ meV}$.

\section{TCL2 Non-Markovian Master Equation and Markovian Limit}
\label{sec:tcl2}

Assuming an initially factorized state $\hat{\rho}(0) = \hat{\rho}_S(0)\otimes\hat{\rho}_{\mathrm{ph}}$ (with $\hat{\rho}_{\mathrm{ph}}$ and $Z_{\mathrm{ph}}$ defined in Sec.~\ref{sec:vpt}), we expand the Nakajima-Zwanzig equation to second order in $\hat{H}_I(t)$ in the time-convolutionless (TCL2) form~\cite{Breuer2002_S}. Including the cavity decay rate $\kappa$ and non-cavity molecular $\ket{e}\to\ket{j}$ decay rates $\gamma_j$ (total $\gamma_e = \gamma_0 + \gamma_1$), the reduced system density operator $\hat{\rho}_S(t)$ obeys Eq.~(2) of the main text:
\begin{equation}
\frac{d\hat{\rho}_S(t)}{dt} = -i[\hat{H}_S(t),\hat{\rho}_S(t)] + \kappa\mathcal{D}[\hat{a}]\hat{\rho}_S(t) + \sum_{j=0,1}\gamma_j\mathcal{D}[\hat{\sigma}_{je}]\hat{\rho}_S(t) + \mathcal{K}_{\mathrm{ph}}[\hat{\rho}_S(t)],
\end{equation}
where $\mathcal{D}[\hat{\mathcal{O}}]\hat{\rho}_S = \hat{\mathcal{O}}\hat{\rho}_S\hat{\mathcal{O}}^\dagger - \frac{1}{2}\{\hat{\mathcal{O}}^\dagger\hat{\mathcal{O}},\hat{\rho}_S\}$ is the Lindblad dissipator; note that because $\hat{V} = \hat{\sigma}_{ee}\hat{\xi}$ commutes strictly with $\hat{a}$, the cavity term $\kappa\mathcal{D}[\hat{a}]$ is strictly invariant under the VPT, while bath dressing of the weak non-cavity jump operators $\hat{\sigma}_{je}$ is negligible for $1 - B^2 \ll 1$ and $\gamma_e \ll \kappa, g$. The phonon dissipator reads
\begin{equation}
\mathcal{K}_{\mathrm{ph}}[\hat{\rho}_S(t)] = -\int_0^t d\tau\, \mathrm{Tr}_{\mathrm{ph}}\left\{\left[\hat{H}_I(t),\left[\hat{U}_0(t,t-\tau)\hat{H}_I(t-\tau)\hat{U}_0^\dagger(t,t-\tau),\hat{\rho}_S(t)\otimes\hat{\rho}_{\mathrm{ph}}\right]\right]\right\},
\end{equation}
with $\hat{U}_0(t,s) = \hat{U}_S(t,s)\otimes e^{-i\sum_k\omega_k\hat{b}_k^\dagger\hat{b}_k (t-s)}$ and time-ordered five-level propagator $\hat{U}_S(t,s) = \mathcal{T}\exp[-i\int_s^t \hat{H}_S(t')\,dt']$ ($\mathcal{T}$ denoting time ordering).

In Eq.~\eqref{eq:S_HI}, the transverse bath correlators read
\begin{equation*}
\langle\hat{B}_x(\tau)\hat{B}_x(0)\rangle_{\mathrm{th}} = B^2[\cosh\phi(\tau) - 1], \qquad
\langle\hat{B}_y(\tau)\hat{B}_y(0)\rangle_{\mathrm{th}} = B^2\sinh\phi(\tau),
\end{equation*}
both governed by the phonon propagator~\cite{McCutcheon2011_S}
\begin{equation}
\phi(\tau) = \int_0^\infty d\omega\,\frac{J(\omega)F^2(\omega)}{\omega^2}\left\{[n(\omega)+1]e^{-i\omega\tau} + n(\omega)e^{i\omega\tau}\right\}.
\end{equation}
At $T = 300\text{ K}$, the total reorganization variance is $\phi(0) = -2\ln B \approx 0.077 \ll 1$, equivalently $1 - B^2 \approx 0.074 \ll 1$ (since $F(\omega)\ll 1$ at low frequencies, while for the intramolecular mode defined in Sec.~\ref{sec:params_qpt} the Huang--Rhys factor is $S_{\mathrm{HE}}=0.25$ with $n(\omega_{\mathrm{HE}})\approx 1.2\times 10^{-3}$ at $\hbar\omega_{\mathrm{HE}} = 173\text{ meV}$). Because $\cosh\phi(\tau)-1 = \mathcal{O}[\phi^2]$ and $\sinh\phi(\tau) = \mathcal{O}[\phi]$ remain small---while the longitudinal correlator carries the dominant spectral weight $\int d\omega\, J(\omega)[1-F(\omega)]^2\coth(\beta\omega/2)$ and $F(\omega)[1-F(\omega)]/\omega$ cross-terms~\cite{McCutcheon2011_S} carry an extra $\omega^{-1}$ suppression at high frequencies---$\mathcal{K}_{\mathrm{ph}}[\hat{\rho}_S(t)]$ reduces cleanly to the longitudinal channel [Eqs.~(3)--(4) of the main text]:
\begin{equation}
\mathcal{K}_{\mathrm{ph}}[\hat{\rho}_S(t)] = \int_0^t d\tau \left\{C(\tau)\left[\tilde{\sigma}_{ee}(t,t-\tau)\hat{\rho}_S(t),\hat{\sigma}_{ee}\right] + \mathrm{H.c.}\right\},
\label{eq:S_Kph}
\end{equation}
with $\tilde{\sigma}_{ee}(t,s) = \hat{U}_S(t,s)\hat{\sigma}_{ee}\hat{U}_S^\dagger(t,s)$ and bath correlation function
\begin{equation}
C(\tau) = \int_0^\infty d\omega\, J(\omega)[1-F(\omega)]^2\left\{[n(\omega)+1]e^{-i\omega\tau} + n(\omega)e^{i\omega\tau}\right\}.
\label{eq:S_Ctau}
\end{equation}

\begin{figure}[htbp]
\centering
\includegraphics[width=0.95\columnwidth]{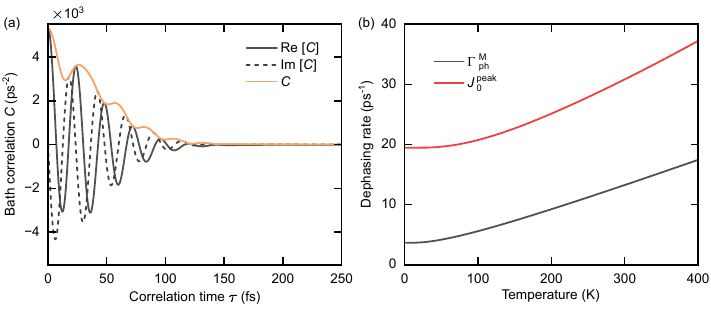}
\caption{Sub-picosecond bath memory decay and temperature scaling of the consistent Markovian Lindblad and peak coherence-dephasing rates. (a) Bath correlation function $C(\tau)$ (in units of $\mathrm{ps}^{-2}$) at $T = 300\text{ K}$, showing real part $\mathrm{Re}[C(\tau)]$ (solid black), imaginary part $\mathrm{Im}[C(\tau)]$ (dashed black), and magnitude $|C(\tau)|$ (solid orange, labeled $C$ in the legend) decaying from $C(0) = 5.30\times 10^3\text{ ps}^{-2}$ within $\sim 100\text{--}150\text{ fs}$. (b) Markovian Lindblad rate $\Gamma_{\mathrm{ph}}^{\mathrm{M}}(T) = 2\bar{\gamma}_{\mathrm{ph}}(t_{\mathrm{gate}})$ (black) and peak instantaneous coherence-dephasing rate $\gamma_{\mathrm{ph}}^{\mathrm{peak}}(T)$ (red, labeled $J_0^{\mathrm{peak}}$ in the legend) versus temperature ($1\text{--}400\text{ K}$), reaching $\Gamma_{\mathrm{ph}}^{\mathrm{M}} = 13.29\text{ ps}^{-1}$ and $\gamma_{\mathrm{ph}}^{\mathrm{peak}} = 30.85\text{ ps}^{-1}$ at $300\text{ K}$.}
\label{fig:S2}
\end{figure}

To characterize the dephasing dynamics in Fig.~2(a), we evaluate the instantaneous coherence-dephasing rate $\gamma_{\mathrm{ph}}(t)$ and its time average $\bar{\gamma}_{\mathrm{ph}}(t)$ governing free excited-state coherence decay, $|\rho_{e0}(t)/\rho_{e0}(0)| = \exp[-\int_0^t \gamma_{\mathrm{ph}}(t')\,dt'] = \exp[-\bar{\gamma}_{\mathrm{ph}}(t)\,t]$:
\begin{equation}
\gamma_{\mathrm{ph}}(t) = \int_0^t \mathrm{Re}[C(\tau)]\,d\tau, \qquad \bar{\gamma}_{\mathrm{ph}}(t) = \frac{1}{t}\int_0^t \gamma_{\mathrm{ph}}(t')\,dt'.
\end{equation}
At $T = 300\text{ K}$, vibrational beating drives $\gamma_{\mathrm{ph}}(t)$ to a peak $\gamma_{\mathrm{ph}}^{\mathrm{peak}} \approx 30.8\text{ ps}^{-1}$ ($30.85\text{ ps}^{-1}$ on the dense temperature grid of Fig.~\ref{fig:S2}) near $t \approx 30\text{ fs}$, before destructive memory interference suppresses it fiftyfold to $\gamma_{\mathrm{ph}}(200\text{ fs}) = 0.61\text{ ps}^{-1}$. Because $\gamma_{\mathrm{ph}}(\infty) = \pi\lim_{\omega\to 0} J_{\mathrm{eff}}(\omega)[2n(\omega)+1] = 0$ for a super-Ohmic bath ($J(\omega)\propto\omega^3$), the integrated dephasing exponent $\int_0^t\gamma_{\mathrm{ph}}(t')\,dt'$ saturates to a finite polaron-sideband constant at $t \gg \omega_b^{-1}$, leaving the algebraic $\bar{\gamma}_{\mathrm{ph}}(t) \propto t^{-1}$ tail shown in Fig.~2(a). For the Markovian (M) benchmark in Figs.~2 and 4, memory effects are neglected by replacing $\mathcal{K}_{\mathrm{ph}}[\hat{\rho}_S(t)]$ with a time-independent Lindblad dephasing term $\Gamma_{\mathrm{ph}}^{\mathrm{M}}(T)\mathcal{D}[\hat{\sigma}_{ee}]\hat{\rho}_S(t)$. Because the asymptotic ($t\to\infty$) Markovian rate vanishes for a super-Ohmic bath, we define a gate-timescale Lindblad coefficient matching the integrated coherence decay over $[0, t_{\mathrm{gate}}]$, $\Gamma_{\mathrm{ph}}^{\mathrm{M}}(T) = 2\bar{\gamma}_{\mathrm{ph}}(t_{\mathrm{gate}})$ [since $\Gamma_{\mathrm{ph}}^{\mathrm{M}}\mathcal{D}[\hat{\sigma}_{ee}]$ damps off-diagonal coherences at $\Gamma_{\mathrm{ph}}^{\mathrm{M}}/2 = \bar{\gamma}_{\mathrm{ph}}$], consistently retaining both spontaneous ($n+1$) and stimulated ($n$) phonon contributions in $\mathrm{Re}[C(\tau)]$ across all temperatures (giving coherence-decay rate $\bar{\gamma}_{\mathrm{ph}}(t_{\mathrm{gate}}) \approx 6.65\text{ ps}^{-1}$ and Lindblad rate $\Gamma_{\mathrm{ph}}^{\mathrm{M}} = 13.29\text{ ps}^{-1}$ at $300\text{ K}$; see Fig.~2(a) and Fig.~\ref{fig:S2}).

Crucially, comparing Eq.~\eqref{eq:S_Kph} with $\Gamma_{\mathrm{ph}}^{\mathrm{M}}(T)\mathcal{D}[\hat{\sigma}_{ee}]$ in the instantaneous Raman-dressed basis explains why NM and M fidelities do not converge even as $T \to 1\text{ K}$ [Fig.~4(a)]. For red-detuned Raman driving ($\Delta_c = \Delta_e \equiv \Delta = +480\text{ meV} \gg \tilde{g}, \tilde{\Omega}_{\mathrm{tot}}$ at $\delta = 0$, with bright state $\ket{b}$, effective detuning $\tilde{\Delta}$, and total renormalized Rabi envelope $\tilde{\Omega}_{\mathrm{tot}}(t)$ defined in Sec.~\ref{sec:swt} and Eq.~(5) of the main text), the adiabatic bright ground state $|\tilde{b}\rangle \simeq \ket{b} - [\tilde{\Omega}_{\mathrm{tot}}(t)/(2\tilde{\Delta})]\ket{e,0}$ and upper dressed state $|\tilde{e}\rangle \simeq \ket{e,0} + [\tilde{\Omega}_{\mathrm{tot}}(t)/(2\tilde{\Delta})]\ket{b}$ are separated by $E_{\tilde{e}} - E_{\tilde{b}} \simeq +\tilde{\Delta} > 0$ ($\hbar\tilde{\Delta} \approx 436\text{ meV}$ at $1\text{ K}$ and $437\text{ meV}$ at $300\text{ K}$). Expanding $\tilde{\sigma}_{ee}(t,t-\tau) \simeq |\tilde{e}\rangle\langle\tilde{e}| - [\tilde{\Omega}_{\mathrm{tot}}(t)/(2\tilde{\Delta})](e^{-i\tilde{\Delta}\tau}|\tilde{e}\rangle\langle\tilde{b}| + e^{+i\tilde{\Delta}\tau}|\tilde{b}\rangle\langle\tilde{e}|)$ in Eq.~\eqref{eq:S_Kph}, the phonon-induced transition rate out of $|\tilde{b}\rangle$ into $|\tilde{e}\rangle$ reads
\begin{equation}
\Gamma_{\tilde{b}\to\tilde{e}}^{\mathrm{NM}}(t) \simeq 2\left[\frac{\tilde{\Omega}_{\mathrm{tot}}(t)}{2\tilde{\Delta}}\right]^2 \mathrm{Re}\!\left[\int_0^t d\tau\, C(\tau)\, e^{-i\tilde{\Delta}\tau}\right] \xrightarrow{\tilde{\Delta} t \gg 1} 2\pi\left[\frac{\tilde{\Omega}_{\mathrm{tot}}(t)}{2\tilde{\Delta}}\right]^2 J_{\mathrm{eff}}(\tilde{\Delta})\, n(\tilde{\Delta}),
\label{eq:S_dressed_heating}
\end{equation}
where $J_{\mathrm{eff}}(\omega) \equiv [1-F(\omega)]^2 J(\omega)$, and the spontaneous-emission ($n+1$) part of Eq.~\eqref{eq:S_Ctau} carries $\delta(\omega + \tilde{\Delta}) = 0$ for $\tilde{\Delta} > 0$, $\omega > 0$ (a red-detuned photon cannot simultaneously excite $\ket{e,0}$ and emit a phonon). Exact TCL2 dynamics therefore respects both the finite bath spectral cutoff [$J_{\mathrm{eff}}(\tilde{\Delta}) \approx 0$ since $\tilde{\Delta} \gg \omega_{\mathrm{HE}}$] and detailed balance [$n(\tilde{\Delta}) \to 0$ as $T \to 0$]~\cite{McCutcheon2011_S,Nazir2016_S,Kaer2010_S,Roy2011_S}, leaving only negligible off-resonant pulse-turn-on overlap at $1\text{ K}$. Conversely, substituting the memoryless white-noise kernel $C_{\mathrm{M}}(\tau) = \Gamma_{\mathrm{ph}}^{\mathrm{M}}(T)\delta(\tau)$ (with the standard half-sided convention $\int_0^t \delta(\tau)\,d\tau = 1/2$) into Eq.~\eqref{eq:S_dressed_heating} yields $\Gamma_{\tilde{b}\to\tilde{e}}^{\mathrm{M}}(t) = [\tilde{\Omega}_{\mathrm{tot}}(t)/(2\tilde{\Delta})]^2\Gamma_{\mathrm{ph}}^{\mathrm{M}}(T)$: its flat, infinite-bandwidth power spectrum violates both the bath spectral cutoff and detailed balance~\cite{Nazir2016_S}. Because zero-point vacuum fluctuations [the $+1$ term in Eq.~\eqref{eq:S_Ctau}] still induce a sub-picosecond polaron-sideband coherence drop as $T \to 0$~\cite{Krummheuer2002_S}, $\Gamma_{\mathrm{ph}}^{\mathrm{M}}(1\text{ K}) = 3.69\text{ ps}^{-1}$ remains nonzero, and the white-noise Lindblad operator unphysically converts these low-frequency zero-point fluctuations into real uphill excitation at $+\tilde{\Delta}$ (subsequently lost via $\kappa\mathcal{D}[\hat{a}]$).

\section{Schrieffer-Wolff Transformation and Single-Pulse Gate Protocol}
\label{sec:swt}

To derive the effective logical-subspace Hamiltonian [Eq.~(5) of the main text], we partition $\hat{H}_S(t) = \hat{H}_{\mathrm{diag}} + \hat{H}_{\mathrm{int}}(t)$ into the block-diagonal part $\hat{H}_{\mathrm{diag}} = \mathrm{diag}(H_{\mathcal{P}}, H_{\mathcal{Q}})$ and the off-diagonal Raman driving interaction $\hat{H}_{\mathrm{int}}(t)$ (with off-diagonal blocks $H_{\mathcal{P}\mathcal{Q}}(t)$ and $H_{\mathcal{Q}\mathcal{P}}(t) = H_{\mathcal{P}\mathcal{Q}}^\dagger(t)$) connecting $\mathcal{P} = \mathrm{span}\{\ket{0,0},\allowbreak\ket{1,0}\}$ and $\mathcal{Q} = \mathrm{span}\{\ket{e,0},\ket{0,1},\ket{1,1}\}$:
\begin{equation}
H_{\mathcal{P}} =
\begin{pmatrix}
0 & 0 \\
0 & \delta
\end{pmatrix}, \qquad
H_{\mathcal{Q}} =
\begin{pmatrix}
\tilde{\Delta}_e & \tilde{g} & \tilde{g} \\
\tilde{g} & \Delta_c & 0 \\
\tilde{g} & 0 & \delta + \Delta_c
\end{pmatrix}, \qquad
H_{\mathcal{P}\mathcal{Q}}(t) =
\begin{pmatrix}
\frac{\tilde{\Omega}_0^*(t)}{2} & 0 & 0 \\
\frac{\tilde{\Omega}_1^*(t)}{2} & 0 & 0
\end{pmatrix}.
\end{equation}
Applying the Schrieffer-Wolff transformation $\hat{H}_{\mathrm{SW}}(t) = e^{\hat{S}(t)}\hat{H}_S(t)e^{-\hat{S}(t)}$ with anti-Hermitian generator $\hat{S}(t)$ chosen to eliminate $\hat{H}_{\mathrm{int}}(t)$ to first order, $[\hat{S}, \hat{H}_{\mathrm{diag}}] = -\hat{H}_{\mathrm{int}}$ (equivalently $[\hat{H}_{\mathrm{diag}}, \hat{S}] = \hat{H}_{\mathrm{int}}$), gives $S_{\mathcal{P}\mathcal{Q}} \approx -H_{\mathcal{P}\mathcal{Q}} H_{\mathcal{Q}}^{-1}$ in the dispersive regime $|\delta| \ll |\tilde{\Delta}_e|$. Because $H_{\mathcal{P}\mathcal{Q}}$ couples $\mathcal{P}$ exclusively to $\ket{e,0}$, only $(H_{\mathcal{Q}}^{-1})_{11} = \tilde{\Delta}^{-1}$ enters the effective qubit block, where
\begin{equation}
\tilde{\Delta} \equiv \tilde{\Delta}_e - \frac{\tilde{g}^2}{\Delta_c} - \frac{\tilde{g}^2}{\delta + \Delta_c} \quad \left(= \tilde{\Delta}_e - \frac{2\tilde{g}^2}{\Delta_c}\ \text{at}\ \delta = 0\right).
\end{equation}
For quantitative pulse calibration in our simulations, we include the cavity damping correction $\mathrm{Re}[(\Delta_c - i\kappa/2)^{-1}] = \Delta_c/[\Delta_c^2 + (\kappa/2)^2]$ (which modifies the $2\tilde{g}^2/\Delta_c$ cavity-pulling term by $(\kappa/2)^2/[\Delta_c^2 + (\kappa/2)^2] \approx 0.69\% < 0.7\%$, and total $\tilde{\Delta}$ by $\approx 0.01\%$, at $\Delta_c = 480\text{ meV}$ and $\kappa = 80\text{ meV}$). Projecting $\hat{H}_{\mathrm{eff}}(t) = \hat{H}_{\mathcal{P}} + \frac{1}{2}[\hat{S}(t),\hat{H}_{\mathrm{int}}(t)]_{\mathcal{P}}$ onto the logical basis $\{\ket{0}_L, \ket{1}_L\}$ yields
\begin{equation}
H_{\mathrm{eff}}(t) =
\begin{pmatrix}
-\frac{|\tilde{\Omega}_0(t)|^2}{4\tilde{\Delta}} & -\frac{\tilde{\Omega}_0^*(t)\tilde{\Omega}_1(t)}{4\tilde{\Delta}} \\
-\frac{\tilde{\Omega}_1^*(t)\tilde{\Omega}_0(t)}{4\tilde{\Delta}} & \delta - \frac{|\tilde{\Omega}_1(t)|^2}{4\tilde{\Delta}}
\end{pmatrix}.
\end{equation}
For real-valued Rabi amplitudes ($\phi_0,\phi_1 \in \{0,\pi\}$, so $\tilde{\Omega}_j(t) \in \mathbb{R}$), dropping the global-phase trace gives the Pauli representation
\begin{equation}
\hat{H}_{\mathrm{Pauli}}(t) = \frac{1}{2}\left[\frac{\tilde{\Omega}_1^2(t) - \tilde{\Omega}_0^2(t)}{4\tilde{\Delta}} - \delta\right]\hat{\sigma}_z^L - \frac{\tilde{\Omega}_0(t)\tilde{\Omega}_1(t)}{4\tilde{\Delta}}\hat{\sigma}_x^L,
\end{equation}
with $\hat{\sigma}_z^L = \ket{0}_L\bra{0}_L - \ket{1}_L\bra{1}_L$ and $\hat{\sigma}_x^L = \ket{0}_L\bra{1}_L + \ket{1}_L\bra{0}_L$.

At two-photon resonance ($\delta = 0$) and for arbitrary phases $(\phi_0,\phi_1)$ with real nonnegative envelope $\tilde{\Omega}_{\mathrm{tot}}(t) = B\Omega_{\mathrm{tot}}(t) \ge 0$, parameterizing
\begin{equation}
\tilde{\Omega}_0(t) = \tilde{\Omega}_{\mathrm{tot}}(t)\sin(\vartheta/2)e^{i\phi_0}, \qquad
\tilde{\Omega}_1(t) = \tilde{\Omega}_{\mathrm{tot}}(t)\cos(\vartheta/2)e^{i\phi_1},
\end{equation}
reduces $H_{\mathrm{eff}}(t)$ directly to the rank-1 bright-state projector $\hat{H}_{\mathrm{eff}}(t) = -[\tilde{\Omega}_{\mathrm{tot}}^2(t)/(4\tilde{\Delta})]\ket{b}\bra{b}$ of main-text Eq.~(5), which selectively shifts $\ket{b} = \sin(\vartheta/2)e^{-i\phi_0}\ket{0}_L + \cos(\vartheta/2)e^{-i\phi_1}\ket{1}_L$ while leaving the orthogonal dark state $\ket{d} = \cos(\vartheta/2)e^{-i\phi_0}\ket{0}_L - \sin(\vartheta/2)e^{-i\phi_1}\ket{1}_L$ untouched~\cite{Arroyo2014_S,Yale2016_S}. Integrating over $[0, t_{\mathrm{gate}}]$ generates the target $2\times 2$ logical gate unitary [acting within $\mathcal{P}$, distinct from the five-level propagator $\hat{U}_S(t,s)$ in Sec.~\ref{sec:tcl2} and rotating-frame $\hat{U}_R(t)$ in Sec.~\ref{sec:rwa}]:
\begin{equation}
\hat{U}_L(\Theta_{\mathrm{targ}}, \vartheta, \phi_0, \phi_1) = \hat{I}_L - \left(1 - e^{i\Theta_{\mathrm{targ}}}\right)\ket{b}\bra{b},
\end{equation}
where $\hat{I}_L = \ket{0}_L\bra{0}_L + \ket{1}_L\bra{1}_L$, up to a global phase. Beyond second-order perturbation theory, the exact lower dressed eigenvalue of the $\{\ket{b},\ket{e,0}\}$ subspace gives the instantaneous phase-accumulation rate $G(t) = -E_{\tilde{b}}(t) = \frac{\tilde{\Delta}}{2}\bigl(\sqrt{1 + \tilde{\Omega}_{\mathrm{tot}}^2(t)/\tilde{\Delta}^2} - 1\bigr)$; prescribing the smooth target profile $G(t) = \Theta_{\mathrm{targ}}\, s(t)/t_{\mathrm{gate}}$ [with $s(t) = \frac{8}{3}\sin^4(\pi t/t_{\mathrm{gate}})$, normalized such that $\int_0^{t_{\mathrm{gate}}} s(t)\,dt/t_{\mathrm{gate}} = 1$] and inverting for $\Omega_{\mathrm{tot}}(t)$ yields
\begin{equation}
\Omega_{\mathrm{tot}}(t) = \frac{1}{B}\sqrt{4\tilde{\Delta}\, G(t)\left[1 + \frac{G(t)}{\tilde{\Delta}}\right]}.
\label{eq:S_pulse_inversion}
\end{equation}
Table~\ref{tab:gates} lists the parameters for $\{\mathrm{X}, \mathrm{Y}/2, \mathrm{H}, \mathrm{T}\}$; all $24$ gates of the single-qubit Clifford group $C_1$ are analogously realized as single-pulse rotations with $\Theta_{\mathrm{targ}} \in [0,\pi]$.

From the Schrieffer-Wolff generator $S_{\mathcal{P}\mathcal{Q}} \approx -H_{\mathcal{P}\mathcal{Q}} H_{\mathcal{Q}}^{-1}$ in Eqs.~\eqref{eq:S_H_matrix}--\eqref{eq:S_pulse_inversion}, under joint detuning $\Delta_c = \Delta_e \equiv \Delta \gg \tilde{g}, \tilde{\Omega}_{\mathrm{tot}}$ at fixed $g,\kappa$ and $\delta = 0$, the first-order excited amplitude scales as $c_e \sim \tilde{\Omega}_{\mathrm{tot}}/\Delta$ and the second-order cavity amplitude as $c_c \sim \tilde{\Omega}_{\mathrm{tot}}\tilde{g}/\Delta^2$. Fixing $\Theta_{\mathrm{targ}} \sim (\tilde{\Omega}_{\mathrm{tot}}^2/\Delta)t_{\mathrm{gate}}$ enforces $\Omega_{\mathrm{tot}}^2 \propto \Delta$, so cumulative molecular loss scales asymptotically as $P_{\mathrm{mol}} = \gamma_e\int_0^{t_{\mathrm{gate}}}\langle\hat{\sigma}_{ee}\rangle\,dt \propto \Delta^{-1}$ whereas cumulative cavity loss scales asymptotically as $P_{\mathrm{cav}} = \kappa\int_0^{t_{\mathrm{gate}}}\langle\hat{a}^\dagger\hat{a}\rangle\,dt \propto \Delta^{-3}$, where $P_{\mathrm{cav}}$ and $P_{\mathrm{mol}}$ represent mean single-gate jump counts evaluated for the $\mathrm{X}$ gate initialized in $\ket{0}_L$ (equivalently averaged over $\{\ket{0}_L, \ket{1}_L\}$ by the symmetric $\vartheta = \pi/2$ coupling) [Figs.~2(b) and 2(d) of the main text; at $\Delta/(2g) = 6$ and $300\text{ K}$, $P_{\mathrm{cav}}^{\mathrm{NM}} = 3.23\times 10^{-3}$ exceeds $P_{\mathrm{mol}}^{\mathrm{NM}} = 2.22\times 10^{-4}$ by $\approx 15\times$, enabling $\mathcal{F}_{\mathrm{X}}^{\mathrm{NM}} = 0.9953$ to closely approach the $\kappa = 0$ lossless limit $0.9984$]. Markovian pure dephasing disrupts this coherent cancellation via $\Gamma_{\tilde{b}\to\tilde{e}}^{\mathrm{M}} \propto \Omega_{\mathrm{tot}}^2/\Delta^2 \propto \Delta^{-1}$, bottlenecking $P_{\mathrm{cav}}$ at the slower asymptotic $\Delta^{-1}$ scaling, inflating cavity loss ninefold at $\Delta/(2g) = 6$ ($P_{\mathrm{cav}}^{\mathrm{M}} = 2.90\times 10^{-2}$), and stalling $\mathcal{F}_{\mathrm{X}}^{\mathrm{M}}$ at $0.9693$. Directly fitting the log--log curves of Fig.~2(d) over the dispersive window $\Delta/(2g) \in [3, 7]$ ($83$ grid points) yields slopes of $-2.95$ for $P_{\mathrm{cav}}^{\mathrm{NM}}$ and $-1.25$ for $P_{\mathrm{cav}}^{\mathrm{M}}$ (approaching $-1.15$ over $[5, 7]$ as the residual coherent $\Delta^{-3}$ component and polaron redshift $R$ recede toward the asymptotic $-1$ limit), alongside $-1.09$ and $-0.97$ for $P_{\mathrm{mol}}^{\mathrm{NM}}$ and $P_{\mathrm{mol}}^{\mathrm{M}}$, respectively.

\begin{table}[htbp]
\centering
\caption{Single-pulse parameterization for the universal single-qubit gate set at $\delta = 0$ (target unitaries $\hat{U}_L$ given up to a global phase).}
\label{tab:gates}
\begin{ruledtabular}
\begin{tabular}{ccccc}
Gate & Target Logical Unitary $\hat{U}_L$ & $\Theta_{\mathrm{targ}}$ & $\vartheta$ & $(\phi_0, \phi_1)$ \\
\colrule
$\mathrm{X}$ & $\begin{pmatrix}0 & 1 \\ 1 & 0\end{pmatrix}$ & $\pi$ & $\pi/2$ & $(\pi, 0)$ \\[8pt]
$\mathrm{Y}/2$ & $\frac{1}{\sqrt{2}}\begin{pmatrix}1 & -1 \\ 1 & 1\end{pmatrix}$ & $\pi/2$ & $\pi/2$ & $(3\pi/2, 0)$ \\[8pt]
$\mathrm{H}$ & $\frac{1}{\sqrt{2}}\begin{pmatrix}1 & 1 \\ 1 & -1\end{pmatrix}$ & $\pi$ & $\pi/4$ & $(\pi, 0)$ \\[8pt]
$\mathrm{T}$ & $\begin{pmatrix}1 & 0 \\ 0 & e^{i\pi/4}\end{pmatrix}$ & $\pi/4$ & $0$ & $(0, 0)$ \\
\end{tabular}
\end{ruledtabular}
\end{table}

\section{Phonon Bath, Quenching, QPT, RB, and Thermal Stability}
\label{sec:params_qpt}

\subsection{Structured Phonon Spectral Density, Parameters, and Multipolar Quenching Check}
The molecular phonon spectral density $J(\omega) = J_{\mathrm{LE}}(\omega) + J_{\mathrm{HE}}(\omega)$ combines a low-energy super-Ohmic acoustic host background and a broadened high-frequency intramolecular vibrational mode:
\begin{equation}
J_{\mathrm{LE}}(\omega) = \alpha_{\mathrm{LE}}\,\omega^3 \exp\!\left(-\frac{\omega}{\omega_b}\right), \qquad
J_{\mathrm{HE}}(\omega) = \frac{S_{\mathrm{HE}}\,\omega_{\mathrm{HE}}^2}{\sqrt{2\pi}\,\sigma_{\mathrm{HE}}}\exp\!\left[-\frac{(\omega - \omega_{\mathrm{HE}})^2}{2\sigma_{\mathrm{HE}}^2}\right],
\end{equation}
where $\alpha_{\mathrm{LE}} = S_{\mathrm{LE}}/\omega_b^2$ sets the acoustic coupling via the low-energy Huang--Rhys factor $S_{\mathrm{LE}} = \int_0^\infty \omega^{-2}J_{\mathrm{LE}}(\omega)\,d\omega = 0.4$ and cutoff $\hbar\omega_b = 15\text{ meV}$ [for the Gaussian-cutoff check in Fig.~\ref{fig:S1}(a), $J_{\mathrm{LE}}^{\mathrm{gau}}(\omega) = \alpha_{\mathrm{LE}}\omega^3\exp[-\omega^2/(2\omega_b^2)]$], while the intramolecular mode has vibrational energy $\hbar\omega_{\mathrm{HE}} = 173\text{ meV}$, Huang--Rhys factor $S_{\mathrm{HE}} = 0.25$, and Gaussian broadening width (standard deviation) $\hbar\sigma_{\mathrm{HE}} = 15\text{ meV}$. Our benchmark parameter set combines single-molecule nanoparticle-on-mirror (NPoM) and molecular nanocavity strong-coupling scales~\cite{Chikkaraddy2018_S,Ojambati2019_S,Chikkaraddy2016_S,Guan2025_S} ($\lambda_q = 665\text{ nm}$, $\kappa = 80\text{ meV}$, $g = 40\text{ meV}$, $\Delta_c = \Delta_e = 480\text{ meV}$, $t_{\mathrm{gate}} = 200\text{ fs}$; matching $\sim 4.5\text{ nm}$ DNA-origami Cy5 nanocavities with optical transition dipole moment $\mu \approx 10\text{ D}$, where single dipolar gap coupling dominates over short-range quenching~\cite{Anger2006_S}) with a near-degenerate $\Lambda$ spin-optical manifold~\cite{Bayliss2020_S} and nominal non-cavity molecular decay $\gamma_e = 66~\mu\text{eV}$ ($1.0\times 10^{11}\text{ s}^{-1}$; symmetric branching $\gamma_0 = \gamma_1 = 33~\mu\text{eV}$).

To verify robustness even in narrower ($\sim 1\text{--}1.5\text{ nm}$) gaps where higher-order multipolar pseudomodes enhance nonradiative quenching~\cite{Delga2014_S,Franke2019_S}, Table~\ref{tab:quench} evaluates the $300\text{ K}$ gate fidelity under enhanced effective decay $\gamma_e = 2\gamma_j$ up to $10\text{ meV}$ ($\gamma_j = 5\text{ meV}$). Because cumulative molecular loss $P_{\mathrm{mol}} = \gamma_e\int_0^{t_{\mathrm{gate}}}\langle\hat{\sigma}_{ee}\rangle\,dt \propto \gamma_e t_{\mathrm{gate}}(\Omega_{\mathrm{tot}}/\Delta)^2$ scales linearly with $\gamma_e$, both $\mathrm{X}$ and $\mathrm{Y}/2$ fidelities remain above $0.990$ even at $\gamma_e = 2\text{ meV}$ ($30\times$ above nominal), confirming wide tolerance against near-field quenching.

\begin{table}[htbp]
\centering
\caption{Sensitivity of $300\text{ K}$ process fidelity and $\mathrm{X}$-gate cumulative molecular loss $P_{\mathrm{mol}}$ at $\Delta/(2g) = 6$, $t_{\mathrm{gate}} = 200\text{ fs}$ to enhanced nonradiative quenching $\gamma_j$ (total $\gamma_e = 2\gamma_j$).}
\label{tab:quench}
\begin{ruledtabular}
\begin{tabular}{ccccc}
$\gamma_j\ (\text{meV})$ & $\gamma_e\ (\text{meV})$ & $\mathcal{F}_{\mathrm{X}}$ & $\mathcal{F}_{\mathrm{Y}/2}$ & $P_{\mathrm{mol}}$ \\
\colrule
$0.033$ (nominal) & $0.066$ & $0.9953$ & $0.9982$ & $2.22\times 10^{-4}$ \\
$0.10$ & $0.20$ & $0.9949$ & $0.9980$ & $6.75\times 10^{-4}$ \\
$0.50$ & $1.00$ & $0.9928$ & $0.9970$ & $3.37\times 10^{-3}$ \\
$1.00$ & $2.00$ & $0.9902$ & $0.9956$ & $6.74\times 10^{-3}$ \\
$2.00$ & $4.00$ & $0.9850$ & $0.9929$ & $1.35\times 10^{-2}$ \\
$5.00$ & $10.0$ & $0.9698$ & $0.9849$ & $3.34\times 10^{-2}$ \\
\end{tabular}
\end{ruledtabular}
\end{table}

\subsection{Quantum Process Tomography (QPT) at \texorpdfstring{$300\text{ K}$}{300 K}}
\begin{figure}[htbp]
\centering
\includegraphics[width=\textwidth]{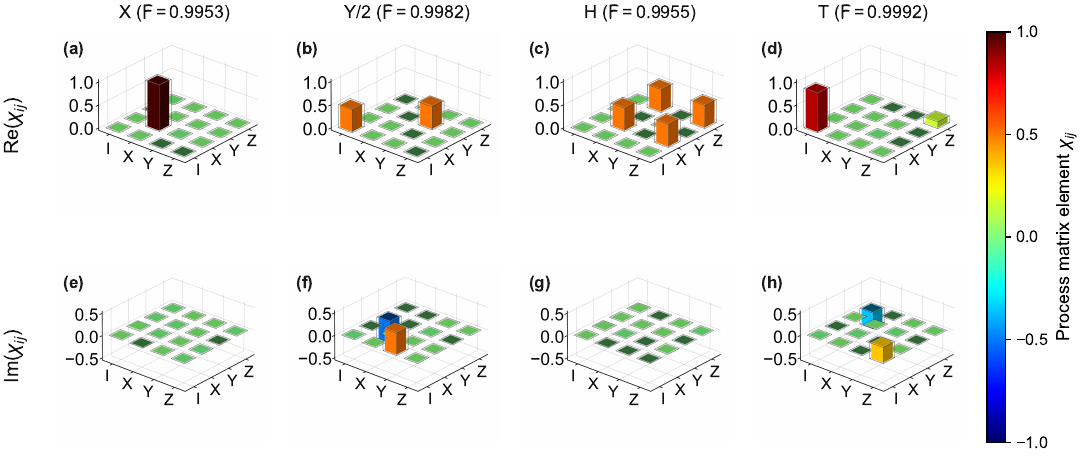}
\caption{Full $300\text{ K}$ quantum process tomography confirms high-fidelity implementation of the universal single-qubit gate set under self-consistent VPT evolution ($B = 0.962$, $R = -36.7\text{ meV}$). (a)--(d) Real part $\mathrm{Re}(\chi_{ij})$ and (e)--(h) imaginary part $\mathrm{Im}(\chi_{ij})$ of the reconstructed $4\times 4$ process matrices $\bm{\chi}$ in the Pauli basis $\{I, X, Y, Z\}$ for $\{\mathrm{X}, \mathrm{Y}/2, \mathrm{H}, \mathrm{T}\}$, yielding process fidelities $\mathcal{F} = 0.9953, 0.9982, 0.9955, 0.9992$ (labeled $F$ in panel headers), respectively.}
\label{fig:S3}
\end{figure}

We integrate the full five-level TCL2 master equation [Eq.~(2) of the main text] for the four linearly independent logical input states $\hat{\rho}_{\mathrm{in}}^{(k)} \in \{\ket{0}_L\bra{0}_L, \ket{0}_L\bra{1}_L, \ket{1}_L\bra{0}_L, \ket{1}_L\bra{1}_L\}$ ($k=1,\dots,4$) embedded in $\mathcal{P}\oplus\mathcal{Q}$. Projecting the evolved state onto $\mathcal{P}$ via $\hat{\rho}_{\mathrm{out}}^{(k)} = \hat{\Pi}_{\mathcal{P}}\hat{\rho}_S^{(k)}(t_{\mathrm{gate}})\hat{\Pi}_{\mathcal{P}}$ (with orthogonal logical projector $\hat{\Pi}_{\mathcal{P}} = \ket{0}_L\bra{0}_L + \ket{1}_L\bra{1}_L$) without postselection or trace renormalization [so any population lost from $\mathcal{P}$ enters directly as $\mathrm{Tr}(\hat{\rho}_{\mathrm{out}}^{(k)}) < 1$], we reconstruct the $4\times 4$ Pauli process matrix $\bm{\chi}$ (with elements $\chi_{ij}$ in the basis $\{\hat{E}_i\} = \{\hat{I}_L, \hat{\sigma}_x^L, \hat{\sigma}_y^L, \hat{\sigma}_z^L\}$, where $\hat{\sigma}_y^L = -i\ket{0}_L\bra{1}_L + i\ket{1}_L\bra{0}_L$) via $\hat{\rho}_{\mathrm{out}}^{(k)} = \sum_{i,j=1}^4 \chi_{ij}\hat{E}_i\hat{\rho}_{\mathrm{in}}^{(k)}\hat{E}_j^\dagger$ and evaluate the QPT process fidelity $\mathcal{F} = \mathrm{Tr}(\bm{\chi}^\dagger\bm{\chi}_{\mathrm{ideal}})$ (strictly real-valued by Hermiticity of $\bm{\chi}$ and $\bm{\chi}_{\mathrm{ideal}}$). Across all figures in this study, the same self-consistent VPT parameters $[B(T), R(T)]$ are applied consistently across the exact $1\text{--}400\text{ K}$ temperature grid, yielding $300\text{ K}$ process fidelities $\mathcal{F} = 0.9953, 0.9982, 0.9955, 0.9992$ for $\{\mathrm{X}, \mathrm{Y}/2, \mathrm{H}, \mathrm{T}\}$ in both Fig.~4(b) (where gate errors $1 - \mathcal{F} = 0.47\%, 0.45\%, 0.18\%, 0.08\%$ for $\{\mathrm{X}, \mathrm{H}, \mathrm{Y}/2, \mathrm{T}\}$ represent $6.5\times, 6.3\times, 7.0\times, 7.8\times$ reductions relative to Markovian errors $3.07\%, 2.86\%, 1.25\%, 0.65\%$) and Fig.~\ref{fig:S3} [corresponding, via the standard trace-preserving relation $F_{\mathrm{avg}} = (2\mathcal{F}+1)/3$~\cite{Nielsen2002_S}, accurate here to $<10^{-3}$ given $<0.4\%$ leakage, to state-averaged gate fidelities $F_{\mathrm{avg}} = 99.69\%$, $99.88\%$, $99.70\%$, $99.95\%$].

\subsection{Clifford Randomized Benchmarking (RB) at \texorpdfstring{$300\text{ K}$}{300 K}}
\begin{figure}[htbp]
\centering
\includegraphics[width=0.72\columnwidth]{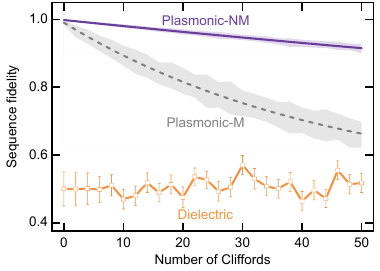}
\caption{Continuous multi-gate Clifford RB demonstrates high-fidelity, sub-percent-error composability at $300\text{ K}$ without intergate bath resets. Mean sequence survival probabilities (``Sequence fidelity'' on the vertical axis) $F_{\mathrm{RB}}(m)$ are shown for the plasmonic nanocavity under NM (purple solid, labeled ``Plasmonic-NM'') and M (gray dashed, labeled ``Plasmonic-M'') ideal-drive dynamics alongside a laser-resonant high-$Q$ dielectric cavity ($\Delta_c = 0$, $\tau_{\mathrm{cav}} = 650\text{ fs}$, $\kappa \approx 1\text{ meV}$; orange squares, labeled ``Dielectric'', $F_{\mathrm{RB}} \approx 0.50$). Shaded bands show $\pm 1$ standard deviation across $100$ random sequences; error bars on the dielectric trace denote the standard error of the mean.}
\label{fig:S4}
\end{figure}

In Fig.~4(c), we perform single-qubit Clifford RB~\cite{Chow2009_S,Magesan2011_S} at $T = 300\text{ K}$ by initializing the system in $\ket{0}_L = \ket{0,0}$ and evolving the full five-level master equation continuously across sequences of $m \in \{0,\dots,50\}$ randomly sampled native $200\text{ fs}$ Clifford gates $C_{i_1},\dots,C_{i_m} \in C_1$ (evaluated on the even grid $m \in \{0,2,\dots,50\}$) followed by a recovery Clifford $C_r \in C_1$ ($100$ random sequences per $m$, totaling $m + 1$ up to $51$ concatenated pulses, with $C_r$ chosen to map the ideal output 50/50 onto $\ket{0}_L$ or $\ket{1}_L$ to cancel readout asymmetry~\cite{Chow2009_S}). The memory integral in Eq.~(3) of the main text [Eq.~\eqref{eq:S_Kph}] is propagated continuously across gate boundaries without intergate bath resets, using a memory horizon $\tau_{\mathrm{max}} = 10\,\omega_b^{-1} \approx 439\text{ fs} > 2 t_{\mathrm{gate}}$. Clean single-exponential decay of the survival probability $F_{\mathrm{RB}}(m) = A p^m + 0.5$ (with SPAM-dependent amplitude $A$ and depolarizing parameter $p$) shows no observable nonexponential memory accumulation over the simulated sequence lengths (though, as established in non-Markovian RB theory~\cite{FigueroaRomero2021_S,Brillant2025_S}, finite-depth exponential decay alone does not strictly exclude all subtle intergate temporal correlations), yielding the average Clifford error $r_{\mathrm{C}} = (1-p)/2$ and state-averaged Clifford gate fidelity $F_{\mathrm{C}} = (1+p)/2$ [note that $F_{\mathrm{C}}$ measures state-averaged fidelity $F_{\mathrm{avg}} = (2\mathcal{F}+1)/3$ averaged over all $24$ gates in $C_1$, whose mean target rotation angle $\approx 0.72\pi$ is smaller than $\pi$, explaining why $F_{\mathrm{C}} = 99.82\%$ exceeds the single-pulse $\mathrm{X}$-gate process fidelity $\mathcal{F}_{\mathrm{X}} = 0.9953$]: under consistent VPT parameters ($B = 0.962$, $R = -36.7\text{ meV}$, $\Gamma_{\mathrm{ph}}^{\mathrm{M}} \approx 13.3\text{ ps}^{-1}$), the ideal-drive plasmonic curves in Fig.~\ref{fig:S4} give $F_{\mathrm{C}}^{\mathrm{NM}} = 99.82\%$ ($r_{\mathrm{C}} = 0.176\%$; $F_{\mathrm{RB}}(50) = 0.918$) versus $F_{\mathrm{C}}^{\mathrm{M}} = 98.86\%$ ($r_{\mathrm{C}} = 1.144\%$; $F_{\mathrm{RB}}(50) = 0.657$), a $6.5$-fold error reduction. As an independent optical ring-down crosstalk and dispersion test, filtering all $m + 1$ (up to $51$) concatenated pulses through the off-resonant plasmonic TCMT filter [$\tau_{\mathrm{cav}} = \hbar/\kappa \approx 8.23\text{ fs}$, Eq.~(6) of the main text and Eq.~\eqref{eq:S_tcmt}, at $\Delta_c = 480\text{ meV}$] yields $F_{\mathrm{C}}^{\mathrm{NM,filt}} = 99.81\%$ ($r_{\mathrm{C}} = 0.191\%$; $F_{\mathrm{RB}}(50) = 0.912$), shifting $F_{\mathrm{C}}$ by $0.015$ percentage points ($<0.02$ percentage points per Clifford), whereas a laser-resonant high-$Q$ dielectric cavity ($\Delta_c = 0$, $\tau_{\mathrm{cav}} = 650\text{ fs}$, corresponding to $\kappa = \hbar/\tau_{\mathrm{cav}} \approx 1.01\text{ meV}$, comparable to the $1\text{ meV}$ dielectric benchmark in Fig.~3) completely depolarizes the state ($F_{\mathrm{RB}} \approx 0.50$; Fig.~\ref{fig:S4}).

Experimentally, neither state initialization nor final readout requires femtosecond-resolved photodetectors, because the $200\text{ fs}$ timescale is needed only during the coherent Raman burst to outrun excited-state optical dephasing; once the pulse sequence terminates (within $\lesssim 10\text{ ps}$ for $51$ gates), the output quantum information resides in the long-lived ground-state logical populations of $\{\ket{0}_L, \ket{1}_L\}$ (nanosecond-to-microsecond spin lifetimes at $300\text{ K}$~\cite{Arroyo2014_S,Bayliss2020_S,Awschalom2018_S}), with any desired measurement basis mapped onto $\{\ket{0}_L, \ket{1}_L\}$ by the final Raman pulse. Prior to the burst, $\ket{0}_L$ can be prepared via polarization- or frequency-selective optical spin pumping~\cite{Press2008_S,Yale2016_S,Bayliss2020_S}; afterward, population readout is performed by time-integrated single-photon counting under spin-selective resonant photoluminescence (optically detected magnetic resonance)~\cite{Awschalom2018_S,Bayliss2020_S}, where broadband plasmonic Purcell enhancement accelerates radiative photon cycling while preserving appreciable radiative quantum yield in $\sim 4\text{--}5\text{ nm}$ spacer gaps~\cite{Anger2006_S,Chikkaraddy2018_S}, or via phase-locked delayed-pulse fluorescence-encoded interferometry as demonstrated on room-temperature single molecules~\cite{Hildner2011_S}. Crucially, in the RB protocol above, finite state-preparation-and-measurement (SPAM) contrast enters only the prefactor $A$ of $F_{\mathrm{RB}}(m) = A p^m + 0.5$, leaving the extracted per-gate depolarizing parameter $p$ and Clifford fidelity $F_{\mathrm{C}}$ insensitive to SPAM errors~\cite{Chow2009_S,Magesan2011_S}.

\subsection{Thermal Robustness Across the Universal Gate Set (\texorpdfstring{$1\text{--}400\text{ K}$}{1-400 K})}
\begin{figure}[htbp]
\centering
\includegraphics[width=0.52\columnwidth]{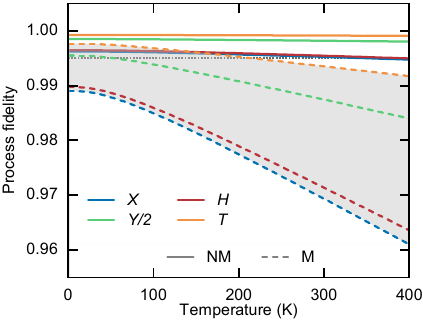}
\caption{Thermal robustness across the full universal gate set $\{\mathrm{X}, \mathrm{H}, \mathrm{Y}/2, \mathrm{T}\}$ from $1\text{ K}$ to $400\text{ K}$ at $\Delta/(2g) = 6$ and $t_{\mathrm{gate}} = 200\text{ fs}$ with self-consistent $[B(T), R(T)]$. Process fidelities $\mathcal{F}$ are shown for $\mathrm{X}$ (blue), $\mathrm{H}$ (red), $\mathrm{Y}/2$ (green), and $\mathrm{T}$ (orange) under exact non-Markovian TCL2 dynamics (NM, solid) and the consistent Markovian Lindblad benchmark (M, dashed). Gray shading spans the Markovian gate spread between $\mathrm{T}$ ($\Theta_{\mathrm{targ}} = \pi/4$) and $\mathrm{X}$ ($\Theta_{\mathrm{targ}} = \pi$), and the horizontal dotted line marks $\mathcal{F} = 0.995$.}
\label{fig:S5}
\end{figure}

While main-text Fig.~4(a) highlights the $\mathrm{X}$ gate across $1\text{--}400\text{ K}$ and Fig.~4(b) compares gate errors at $300\text{ K}$, Fig.~\ref{fig:S5} presents the complete $1\text{--}400\text{ K}$ process-fidelity profiles for all four universal gates $\{\mathrm{X}, \mathrm{H}, \mathrm{Y}/2, \mathrm{T}\}$ under both NM and M evolution. At $T = 1\text{ K}$, $\mathcal{F}_{\mathrm{X}}^{\mathrm{NM}} = 0.9963$ approaches the phonon-free ($\mathcal{K}_{\mathrm{ph}} = 0$) cavity-damping limit ($0.9967$), whereas Markovian white-noise pure dephasing [$\Gamma_{\mathrm{ph}}^{\mathrm{M}}(1\text{ K}) = 3.69\text{ ps}^{-1}$] drops to $\mathcal{F}_{\mathrm{X}}^{\mathrm{M}}(1\text{ K}) = 0.9890$ due to spurious spectral-cutoff- and detailed-balance-violating excitation across $+\tilde{\Delta}$ [Eq.~\eqref{eq:S_dressed_heating}, Sec.~\ref{sec:tcl2}]~\cite{McCutcheon2011_S,Nazir2016_S,Krummheuer2002_S}. Under M dynamics, because $\Omega_{\mathrm{tot}}^2 \propto \Theta_{\mathrm{targ}}$, incoherent scattering scales proportionally with the target rotation angle $\Theta_{\mathrm{targ}} \in \{\pi/4, \pi/2, \pi\}$, widening the Markovian fidelity spread (gray shaded band in Fig.~\ref{fig:S5}) from $0.9977\text{--}0.9890$ at $1\text{ K}$ to $0.9917\text{--}0.9610$ at $400\text{ K}$ ($\mathcal{F}_{\mathrm{X}}^{\mathrm{M}}: 0.9890 \to 0.9693 \to 0.9610$ at $1, 300, 400\text{ K}$). By contrast, under NM dynamics all four gates remain tightly clustered and nearly temperature-independent across $1\text{--}400\text{ K}$: $\mathcal{F}_{\mathrm{T}}$ shifts only from $0.9993$ to $0.9991$, $\mathcal{F}_{\mathrm{Y}/2}$ from $0.9985$ to $0.9981$, $\mathcal{F}_{\mathrm{H}}$ from $0.9965$ to $0.9950$, and $\mathcal{F}_{\mathrm{X}}$ from $0.9963$ to $0.9953$ ($300\text{ K}$) and $0.9948$ ($400\text{ K}$, an absolute error increase from $0.37\%$ to $0.52\%$).

Quantitatively, this uniform thermal resilience arises from the interplay of high-frequency vibrational freezing, ultrafast dispersive filtering, and stable polaron renormalization. Over the entire $1\text{--}400\text{ K}$ span, the $173\text{ meV}$ intramolecular vibration ($\approx 2008\text{ K}$) remains thermally frozen [$n(\omega_{\mathrm{HE}}) = 0$, $1.2\times 10^{-3}$, and $6.7\times 10^{-3}$ at $1, 300, 400\text{ K}$], contributing a nearly temperature-invariant baseline $\approx 0.06$ to $\int_0^{t_{\mathrm{gate}}}\gamma_{\mathrm{ph}}(t')\,dt'$. Meanwhile, although low-energy Bose occupation $n(15\text{ meV})$ increases from $0$ ($1\text{ K}$) to $1.83$ ($400\text{ K}$)---boosting the Markovian Lindblad rate $\Gamma_{\mathrm{ph}}^{\mathrm{M}}(T)$ nearly fivefold from $3.69\text{ ps}^{-1}$ to $17.5\text{ ps}^{-1}$---under NM dynamics the $200\text{ fs}$ $\sin^2$ Raman pulse acts as a dynamic spectral high-pass filter, with coherent memory cancellation reducing the instantaneous rate at $t_{\mathrm{gate}}=200\text{ fs}$ to $\gamma_{\mathrm{ph}}(200\text{ fs}) = -0.13, 0.61, 0.82\text{ ps}^{-1}$ at $1, 300, 400\text{ K}$, while far-detuned Raman operation bounds the time-averaged excited-state population for $\Theta_{\mathrm{targ}}=\pi$ to $\langle\hat{\sigma}_{ee}\rangle_{\mathrm{avg}} = t_{\mathrm{gate}}^{-1}\int_0^{t_{\mathrm{gate}}}\langle\hat{\sigma}_{ee}(t)\rangle\,dt = P_{\mathrm{mol}}/(\gamma_e t_{\mathrm{gate}}) \approx 1.1\%$ (integrated occupancy time $\approx 2.22\text{ fs}$ out of $200\text{ fs}$, and half or a quarter thereof for $\mathrm{Y}/2$ and $\mathrm{T}$). In parallel, the VPT parameters vary mildly with temperature [$B(1\text{ K})=0.9610$ to $B(400\text{ K})=0.9627$; $R = -37.7$ to $-36.2\text{ meV}$], keeping virtual-excitation cavity leakage ($P_{\mathrm{cav}} \approx 3.2\times 10^{-3}$ for $\mathrm{X}$) stable. Relative to the unrenormalized limit ($B=1, R=0$), where $\mathcal{F}_{\mathrm{X}}(400\text{ K}) = 0.9951$, including the self-consistent polaron redshift $R \approx -36.2\text{ meV}$ slightly lowers the effective detuning $\tilde{\Delta}_e = \Delta_e + R = 443.8\text{ meV}$, shifting $\mathcal{F}_{\mathrm{X}}(400\text{ K})$ by $3.5\times 10^{-4}$ to $0.9948$ while all $300\text{ K}$ fidelities remain $\ge 0.9953$.

\section{Single-Mode Cavity Pulse Response, Calibration, and Fluence}
\label{sec:tcmt}

\subsection{Temporal Coupled-Mode Theory and Off-Resonant Scaling}
Consider a single dominant photonic dipolar gap mode of resonance frequency $\omega_{\mathrm{cav}}$, total energy decay rate $\kappa = \kappa_{\mathrm{rad}} + \kappa_{\mathrm{nr}} = \tau_{\mathrm{cav}}^{-1}$ (combining radiative decay $\kappa_{\mathrm{rad}}$ and nonradiative Ohmic absorption $\kappa_{\mathrm{nr}}$), radiation efficiency $\eta_{\mathrm{rad}} = \kappa_{\mathrm{rad}}/\kappa$, and effective mode volume $V_{\mathrm{eff}}$. Subwavelength higher-order multipolar plasmonic modes decouple almost completely from far-field plane-wave excitation and enter only the local nonradiative rate $\gamma_e$~\cite{Delga2014_S}, preserving the single-mode driven response for the external field $E_{\mathrm{in}}(t)$. Under $E_{\mathrm{in}}(t)$ at carrier frequency $\omega_L = \nu_1$ (detuning $\Delta_c = \omega_{\mathrm{cav}} - \omega_L$), the energy-normalized classical cavity amplitude $a$ (distinct from the quantum operator $\hat{a}$) in single-mode temporal coupled-mode theory~\cite{Fan2003_S} obeys $\dot{a} = -(\kappa/2 + i\Delta_c)a + \sqrt{\kappa_{\mathrm{in}}}\,s_{\mathrm{in}}$ for input-port coupling rate $\kappa_{\mathrm{in}}$ and incident wave amplitude $s_{\mathrm{in}}$. Expressing the cavity field $E_{\mathrm{cav}}(t) \propto a(t)$ in terms of $E_{\mathrm{in}}(t) \propto s_{\mathrm{in}}(t)$ and fixing the steady-state on-resonance ($\Delta_c = 0$) ratio $E_{\mathrm{cav}}/E_{\mathrm{in}} = f_{\mathrm{res}}$ directly sets the driving prefactor to $(\kappa/2)f_{\mathrm{res}}$, yielding Eq.~(6) of the main text:
\begin{equation}
\frac{dE_{\mathrm{cav}}(t)}{dt} = -\left(\frac{\kappa}{2} + i\Delta_c\right)E_{\mathrm{cav}}(t) + \frac{\kappa}{2}f_{\mathrm{res}}E_{\mathrm{in}}(t),
\label{eq:S_tcmt}
\end{equation}
with $E_{\mathrm{loc}}(t) = E_{\mathrm{in}}(t) + E_{\mathrm{cav}}(t)$ and on-resonance ($\Delta_c = 0$) cavity field enhancement $|f_{\mathrm{res}}| \propto (\tau_{\mathrm{cav}}/V_{\mathrm{eff}})^{1/2} = (\kappa V_{\mathrm{eff}})^{-1/2}$ at given radiative efficiency $\eta_{\mathrm{rad}}$~\cite{Sauvan2013_S,Tang2024_S} (taken real and positive, $f_{\mathrm{res}} > 0$, without loss of generality). In steady state for $|\Delta_c| \gg \kappa/2$, $|E_{\mathrm{cav}}/E_{\mathrm{in}}|^2 \approx |f_{\mathrm{res}}|^2\kappa^2/(4\Delta_c^2) = |f_{\mathrm{res}}|^2(2\Delta_c\tau_{\mathrm{cav}})^{-2} \propto \kappa/(V_{\mathrm{eff}}\Delta_c^2)$, while the group delay $\tau_g(\Delta_c) = (\kappa/2)/[\Delta_c^2 + (\kappa/2)^2] \approx (\kappa/2)/\Delta_c^2$ is compressed to $\tau_g \approx 0.11\text{ fs} \ll t_{\mathrm{gate}}$ for $\kappa = 80\text{ meV}$ and $\Delta_c = 480\text{ meV}$.

\subsection{Exact First-Order-Hold Integration and Pulse-Area Calibration}
On a uniform grid $t_k = k\Delta t$ of step $\Delta t$, Eq.~\eqref{eq:S_tcmt} is integrated without phase-lag bias via the exact first-order-hold (FOH) recurrence with complex pole $\zeta = \kappa/2 + i\Delta_c$ and $x = \zeta\Delta t$:
\begin{equation}
E_{\mathrm{cav}}(t_k) = e^{-x}E_{\mathrm{cav}}(t_{k-1}) + \frac{\kappa f_{\mathrm{res}}}{2\zeta}\left[c_0 E_{\mathrm{in}}(t_{k-1}) + c_1 E_{\mathrm{in}}(t_k)\right],
\end{equation}
where $c_1 = 1 - (1 - e^{-x})/x$ and $c_0 = (1 - e^{-x}) - c_1$. In Fig.~3(a), the in-gate average local intensity enhancement is $\bar{F}_{\mathrm{cav}} = \int_0^{t_{\mathrm{gate}}}|E_{\mathrm{loc}}(t)|^2\,dt/\int_0^{t_{\mathrm{gate}}}|E_{\mathrm{in}}(t)|^2\,dt$, whereas in Fig.~3(b), scanning $\tau_{\mathrm{cav}}$ at constant $V_{\mathrm{eff}}$ preserves $|f_{\mathrm{res}}(\tau_{\mathrm{cav}})|^2 \propto \tau_{\mathrm{cav}}$ and evaluates the $V_{\mathrm{eff}}$-independent cavity enhancement retention
\begin{equation}
\frac{\bar{F}_{\mathrm{cav}}}{|f_{\mathrm{res}}|^2} \simeq \frac{\int_0^{t_{\mathrm{gate}}}|E_{\mathrm{cav}}(t)|^2\,dt}{|f_{\mathrm{res}}|^2\int_0^{t_{\mathrm{gate}}}|E_{\mathrm{in}}(t)|^2\,dt},
\end{equation}
which is exact for the cavity-field contribution $E_{\mathrm{cav}} \propto f_{\mathrm{res}}$ dominating whenever $|E_{\mathrm{cav}}| \gg |E_{\mathrm{in}}|$.

For the rotation-angle and QPT evaluations in Fig.~3, denoting the cavity-filtered complex channel Rabi envelopes by $\Omega_{j,\mathrm{loc}}(t) \propto E_{\mathrm{loc}}(t)$ ($j\in\{0,1\}$) and the total local Rabi amplitude by $|\Omega_{\mathrm{loc}}(t)| = [|\Omega_{0,\mathrm{loc}}(t)|^2 + |\Omega_{1,\mathrm{loc}}(t)|^2]^{1/2}$, the scalar incident amplitude scaling $\xi$ (distinct from the bath-displacement generator $\hat{\xi}$ in Sec.~\ref{sec:vpt}) is calibrated so that $\Theta(\infty;\xi) = \Theta_{\mathrm{targ}}$, where
\begin{equation}
\Theta(t;\xi) = \int_0^t \frac{\tilde{\Delta}}{2}\left(\sqrt{1 + \frac{B^2\xi^2|\Omega_{\mathrm{loc}}(t')|^2}{\tilde{\Delta}^2}} - 1\right)dt',
\end{equation}
and the exponential tail beyond $T_{\mathrm{end}} = 500\text{ fs}$ is included analytically as $\Theta(\infty;\xi) - \Theta(T_{\mathrm{end}};\xi) = \tilde{\Delta}\tau_{\mathrm{cav}}[(v_0 - 1) - \ln((v_0+1)/2)]$ with $v_0 = \sqrt{1 + u_0^2}$ and $u_0 = B\xi|\Omega_{\mathrm{loc}}(T_{\mathrm{end}})|/\tilde{\Delta}$. The cavity-filtered complex envelopes $\Omega_{j,\mathrm{loc}}(t)$ on $[0, t_{\mathrm{gate}}]$ (generated for external filter lifetime $\tau_{\mathrm{cav}}$ and laser-cavity detuning $\Delta_c \in \{0, 480\text{ meV}\}$) are then inserted into the fixed reference five-level master equation (with internal cavity-QED parameters fixed to $\Delta_e = \Delta_c^{\mathrm{QED}} = 480\text{ meV}$ and $\kappa_{\mathrm{QED}} = 80\text{ meV}$, distinct from the swept external filter parameters) to isolate pure linear bandwidth-filtering fidelity $\mathcal{F}_{\mathrm{X}}(\tau_{\mathrm{cav}})$.

\subsection{Incident Optical Intensity and Damage-Threshold Assessment}
To verify experimental feasibility, we convert the required single-channel peak Rabi frequency for an $\mathrm{X}$ gate at $t_{\mathrm{gate}} = 200\text{ fs}$ and $\Delta/(2g) = 6$, $\hbar\Omega_{0,1}^{\mathrm{peak}} = 166.5\text{ meV}$, into optical intensity and pulse fluence $\Phi$. For our primary single-mode $\sim 4.5\text{ nm}$ DNA-origami NPoM benchmark with transition dipole moment $\mu \approx 10\text{ D} = 3.34\times 10^{-29}\text{ C}\cdot\text{m}$~\cite{Chikkaraddy2018_S}, the required peak local electric field is $E_{\mathrm{loc}}^{\mathrm{peak}} = \hbar\Omega_{0,1}^{\mathrm{peak}}/\mu \approx 8.0\times 10^8\text{ V/m}$ (local peak intensity $I_{\mathrm{loc}}^{\mathrm{peak}} = \frac{1}{2}c\varepsilon_0|E_{\mathrm{loc}}^{\mathrm{peak}}|^2 \approx 8.5\times 10^{10}\text{ W/cm}^2$, with speed of light $c$ and vacuum permittivity $\varepsilon_0$). With the off-resonant plasmonic intensity enhancement $|E_{\mathrm{loc}}/E_{\mathrm{in}}|^2 = 1.11\times 10^3$ from Fig.~3(a) ($\Delta_c = 480\text{ meV}$, on-resonance $f_{\mathrm{res}} = 400$~\cite{You2025_S}, i.e., resonant intensity enhancement $f_{\mathrm{res}}^2 = 1.6\times 10^5$ times off-resonant retention $6.9\times 10^{-3}$), the required free-space incident peak intensity per Raman channel is reduced to $I_{\mathrm{in}}^{\mathrm{peak}} \approx 7.7\times 10^7\text{ W/cm}^2$. For our $\Omega_j(t)\propto \sin^2(\pi t/t_{\mathrm{gate}})$ envelope, the effective intensity duration is $\tau_{\mathrm{eff}} = \int_0^{t_{\mathrm{gate}}} \sin^4(\pi t/t_{\mathrm{gate}})\,dt = \frac{3}{8}t_{\mathrm{gate}} = 75\text{ fs}$, giving a single-pulse incident fluence of $\Phi_{\mathrm{in}} = I_{\mathrm{in}}^{\mathrm{peak}}\tau_{\mathrm{eff}} \approx 5.8\ \mu\text{J/cm}^2$ per arm ($\sim 12\ \mu\text{J/cm}^2$ combined). Even for a smaller conservative dipole $\mu \approx 3.8\text{ D}$ (methylene blue~\cite{Chikkaraddy2016_S}), $\Phi_{\mathrm{in}}$ increases only to $\approx 40\ \mu\text{J/cm}^2$ per arm ($\sim 80\ \mu\text{J/cm}^2$ combined).

In the cavity-free limit ($g = 0$, $|E_{\mathrm{loc}}/E_{\mathrm{in}}|^2 = 1$, so $\tilde{\Delta} \to \tilde{\Delta}_e = \Delta_e + R$ with $\hbar\tilde{\Delta}_e = 443.3\text{ meV}$ and $B = 0.962$ at $300\text{ K}$), driving the same $200\text{ fs}$ $\mathrm{X}$ gate [$\Theta_{\mathrm{targ}} = \pi$, $\vartheta = \pi/2$, $|\Omega_{0,1}(t)|^2 = \frac{1}{2}\Omega_{\mathrm{tot}}^2(t)$, and $\hbar|\Omega_j(t)| = \mu|E_j(t)|$] via Eq.~\eqref{eq:S_pulse_inversion} yields the single-arm free-space fluence (restoring explicit $\hbar$ in SI units, with $\tilde{\Delta}_e$ in angular-frequency units)
\begin{equation}
\Phi_{\mathrm{free}} = \frac{1}{2}c\varepsilon_0\int_0^{t_{\mathrm{gate}}}|E_0(t)|^2\,dt = \frac{\pi c\varepsilon_0\hbar(\hbar\tilde{\Delta}_e)}{\mu^2 B^2}\left(1 + \frac{35\pi}{18\,\tilde{\Delta}_e t_{\mathrm{gate}}}\right),
\label{eq:S_Phi_free}
\end{equation}
where the parenthetical factor captures the nonperturbative $G(t)/\tilde{\Delta}_e$ dressed-eigenvalue correction ($+4.5\%$ above the leading Schrieffer--Wolff estimate $6.07\text{ mJ/cm}^2$). Evaluating Eq.~\eqref{eq:S_Phi_free} gives $\Phi_{\mathrm{free}} = 6.34\text{ mJ/cm}^2$ per arm from exact pulse integration---slightly below $I_{\mathrm{free}}^{\mathrm{peak}}\tau_{\mathrm{eff}} \approx 6.44\text{ mJ/cm}^2$ at peak intensity $I_{\mathrm{free}}^{\mathrm{peak}} \approx 8.6\times 10^{10}\text{ W/cm}^2$ because the nonperturbative $G(t)/\tilde{\Delta}_e$ factor slightly narrows the intensity envelope relative to a pure $\sin^4$ shape ($\sim 6.4\text{ mJ/cm}^2$ per arm for $\mu = 10\text{ D}$, and $\approx 44\text{ mJ/cm}^2$ per arm for $\mu = 3.8\text{ D}$)---directly matching $\Phi_{\mathrm{in}}$ scaled by the $1.11\times 10^3$ off-resonant enhancement. While resonant femtosecond pulses can coherently manipulate single molecules in free space at room temperature~\cite{Hildner2011_S}, off-resonant femtosecond stimulated Raman driving of organic chromophores in free space requires macroscopic pump fluences of $1\text{--}4\text{ mJ/cm}^2$~\cite{Kukura2007_S,Ashner2018_S}; delivering $\sim 6.4\text{ mJ/cm}^2$ ($\sim 85\text{ GW/cm}^2$ far-field peak intensity) across an entire diffraction-limited focal volume accelerates wide-area two-step multiphoton photolysis and host-matrix photodamage unless liquid flow cells continuously refresh the sample~\cite{Eggeling1998_S,Ashner2018_S,Toninelli2021_S}, an option unavailable for stationary solid-state qubits. Inside the nanocavity, far-red-detuned Raman driving ($\Delta = 480\text{ meV}$) instead confines the high field strictly within the nanoscale dielectric gap while keeping real excited-state occupancy purely virtual ($\langle\hat{\sigma}_{ee}\rangle_{\mathrm{avg}} \approx 1.1\%$ over $200\text{ fs}$).

Furthermore, as an order-of-magnitude experimental benchmark, $\Phi_{\mathrm{free}} \approx 6.4\text{ mJ/cm}^2$ already exceeds the single-pulse femtosecond size-reduction and Coulomb-explosion fragmentation threshold measured for aqueous colloidal gold nanoparticles under $\sim 150\text{ fs}$ excitation ($\Phi_{\mathrm{melt}}^{\mathrm{Au}} = 3.6 \pm 0.5\text{ mJ/cm}^2$ at $532\text{ nm}$ and $7.3 \pm 1.5\text{ mJ/cm}^2$ at $400\text{ nm}$~\cite{Werner2011_S}, alongside $\sim 1\text{--}10\text{ mJ/cm}^2$ reshaping thresholds for colloidal gold nanorods~\cite{Link1999_S}). Although quantitative damage thresholds depend on excitation wavelength, pulse duration, repetition rate, and dry nanogap geometry (with near-infrared $900\text{ nm}$ interband absorption in Au weaker than at $532\text{ nm}$), the fluence ordering $\Phi_{\mathrm{in}}\ (\sim 6~\mu\text{J/cm}^2) \ll \Phi_{\mathrm{melt}}^{\mathrm{Au}}\ (3.6\text{ mJ/cm}^2) < \Phi_{\mathrm{free}}\ (\sim 6.4\text{ mJ/cm}^2)$ leaves a $>300$-fold single-pulse safety margin against this benchmark (even for combined two-arm driving, $\sim 12~\mu\text{J/cm}^2$, and remaining $\sim 45\times$ below it for $\mu = 3.8\text{ D}$), well below both nanoparticle fragmentation and pulsed optomechanical NPoM structural-reshaping regimes~\cite{Lombardi2018_S}. Operating more than two orders of magnitude below melting thresholds also keeps transient hot-electron heating sufficiently weak that the gold permittivity $\varepsilon_{\mathrm{Au}}(\omega)$ and gap-plasmon resonance $\omega_{\mathrm{cav}}$ stay within the linear response regime without dynamic detuning drift during the $200\text{ fs}$ gate; under prolonged operation, pairing these low single-pulse fluences with low-duty-cycle burst gating (rather than continuous $\sim 80\text{ MHz}$ pulse trains~\cite{Benz2016_S,Ojambati2019_S}) mitigates cumulative atomic-scale surface drift.

\makeatletter
\global\let\@FMN@list\@empty
\def\bibsection{%
  \par
  \begingroup
    \baselineskip18\p@
    \bib@device{\hsize}{72\p@}%
  \endgroup
  \nobreak\@nobreaktrue
  \addvspace{10\p@}%
}%
\def\endthebibliography{%
  \auto@bib@innerbib
  \edef\@currentlabel{\arabic{NAT@ctr}}%
  \label{LastBibItemSM}%
  \endNAT@thebibliography
  \aftergroup\auto@bib@empty
}%
\makeatother

\end{document}